\documentclass[12pt]{article}
\usepackage{indentfirst}
\usepackage{graphicx}
\usepackage{placeins}
\usepackage{booktabs}
\usepackage{amsmath}
\usepackage{subcaption}
\usepackage[hidelinks]{hyperref}
\usepackage{cleveref}
\usepackage{wrapfig}
\usepackage{soul,xcolor}
\usepackage[margin=1in]{geometry}
\usepackage[percent]{overpic}
\usepackage{caption}
\usepackage{longtable}
\usepackage{array}
\usepackage{authblk}

\begin{document}
\captionsetup{justification=centering}
\title{Machine Learning-Assisted Design of Self-Complementary Metasurfaces for Enhanced Mechanical Retention}

\author[1,*]{Yufeng Xi}
\author[2]{Mitchell Anthamatten}
\author[1,3]{Hesam Askari}
\affil[1]{Materials Science Program, University of Rochester}
\affil[2]{Department of Chemical and Sustainability Engineering, University of Rochester}
\affil[3]{Department of Mechanical Engineering, University of Rochester}

\affil[*]{Corresponding author: \texttt{yxi7@ur.rochester.edu}}

\maketitle

\section{Abstract} 

Self-complementary metasurfaces provide mechanical retention through geometric interlocking, interfacial adhesion, or both. Designing these interfaces requires balancing mechanical retention against local stress while accounting for how interface geometry affects deformation and failure. Machine learning (ML) surrogate models can accelerate this process, but their reliability depends on the training dataset's coverage. To tailor interface geometry to increase pull-off force while keeping the maximum von Mises stress below the material yield stress, we develop a closed-loop ML–FEA framework that generates candidate geometries, verifies their mechanical responses through finite element analysis (FEA), and iteratively updates surrogate models. A geometry-aware surrogate model incorporates geometric descriptors and multitask predictions of pull-off force, maximum effective stress, and simulation feasibility. We evaluate the framework for interlocking and non-interlocking interfaces and compare it with an open-loop approach trained on a substantially larger fixed dataset. For interlocking interfaces, the closed-loop framework achieves a 37.09\% improvement in pull-off force with 765 FEA evaluations, outperforming the open-loop approach, which yields a 0.66\% improvement with 5,375 training simulations. For non-interlocking interfaces, the optimized design achieves a 13.99\% improvement in pull-off force despite a shorter contact length by retaining more active cohesive elements at larger separation distances. These results show how interface geometry and cohesive damage progression can be tailored to improve mechanical retention, while demonstrating a data-efficient approach to geometry optimization under stress constraints. 

\section{Introduction}

Snap-fit interfaces consist of complementary surface features that deform during engagement, mechanically interlocking and connecting two components~\cite{1998SnapFit}. By reducing the need for additional fasteners and enabling convenient engagement and disengagement, snap-fit designs have found widespread applications in electronic enclosures, automotive components, packaging, and modular additively manufactured structures~\cite{Harlalka2016DFMA,Genc2000AttachmentDesign,2016SnapFit}. More recently, geometrically complementary interfaces have attracted interest in microscale applications, including microelectromechanical systems (MEMS), biomedical devices, and microassembly~\cite{Kohler2017Microsnapfits,Xie2020Modular,
Wei2020Perfusion,Deiana2024PlasmaSeparation}. Of particular interest are self-complementary metasurfaces, whose matching surface features form a continuous interface upon engagement and can resist separation through geometric interlocking, interfacial adhesion, or both. The geometry of these features governs the deformation and contact conditions during engagement and disengagement, providing a broad design space for tailoring mechanical resistance, effective stress, and ultimately the performance of the assembly.

In addition to geometry, material properties play a critical role in determining the mechanical performance of self-complementary interfaces. During engagement and disengagement, the surface features undergo deformation, making material stiffness and elastic recoverability important factors in ensuring reversible operation. Compliant materials, such as elastomeric polymers, can accommodate relatively large deformations while maintaining the ability to recover their original shape, making them attractive for repeated engagement and disengagement~\cite{2016SnapFit}. Previous studies have demonstrated that snap-fit performance is strongly governed by geometry and material compliance~\cite{Torossian2015SnapFits, ElOtmani2023SnapFit,Manan2025Cantilever,Yoshida2020Mechanics}. Aside from their elastic response, polymeric materials can also exhibit interfacial adhesion, providing an additional mechanism for resisting separation. For example, Jeske et al. investigated microscale self-complementary sinusoidal interfaces in which interfacial adhesion was the primary source of mechanical retention~\cite{Jeske2025Adhesion}. Despite these advances, systematically optimizing surface geometry while accounting for the combined contributions of elastic deformation, geometric interlocking, and interfacial adhesion remains challenging.

The maximum force required to separate the mating surfaces, known as the pull-off force, is a measure of mechanical retention. Increasing geometric interlocking can enhance pull-off force by creating a larger mechanical barrier to separation, but it may also increase local stresses within the surface features. If these stresses exceed the material's yield strength, irreversible deformation or damage may occur, compromising the interface's ability to repeatedly engage and disengage. This motivates the development of optimization approaches that maximize pull-off force while maintaining effective stresses below the material yield threshold. For interfaces governed by adhesion, geometry also affects the distribution of loading and the progression of cohesive damage by controlling stress concentration. Understanding these effects is important for improving retention beyond the simple goal of increasing the interface contact length, without considering stress concentrations arising from feature geometry.

Experimentally investigating the influence of surface geometry on pull-off force and structural integrity requires manufacturing and testing numerous physical samples, making extensive design-space exploration costly and time-consuming. Finite element analysis (FEA) provides a computational alternative for systematically evaluating the relationships among geometry, deformation, stress, and mechanical performance. Previous studies have employed FEA, often in conjunction with experiments, to quantify the influence of geometric parameters on snap-fit engagement and disengagement forces~\cite{ElOtmani2023SnapFit,Manan2025Cantilever,abdulmanan2023parametric}. However, conventional parametric FEA studies generally investigate geometries within a prescribed parameterization, limiting their ability to explore more general surface configurations. Expanding the search beyond these predefined geometries may require substantially more high-fidelity simulations, making exhaustive design-space exploration computationally expensive. 

Machine learning surrogate models have increasingly been employed to approximate computationally expensive FEA responses and accelerate structural design-space exploration~\cite{Jordan2015MachineLearning,badarinath2021machine,moustapha2019surrogate}. Tree-based ensemble methods have been used to approximate nonlinear relationships between geometric features and mechanical responses~\cite{ExtraTrees,Friedman2008RuleEnsembles,Suttakul2024Lattices,Huang2024ColdFormedSteel}, while neural-network-based approaches have been employed for geometry optimization and the generation of designs with desired mechanical performance~\cite{shukla2024deep,Sun2023PhysicsInformed,Koratikere2024Airfoil,Viquerat2021Shape,Keramati2026Generative}. However, their predictive accuracy depends strongly on the quality and coverage of the training data, particularly when optimization explores geometries beyond the initial design space. One approach to improving surrogate reliability is to expand the initial training dataset through additional high-fidelity simulations, although this can substantially increase computational cost. Alternatively, a closed-loop approach can selectively evaluate promising candidate geometries using FEA and incorporate their verified mechanical responses into the training dataset, allowing the surrogate model to improve iteratively during optimization. An important question is whether targeted, iterative FEA feedback can identify interface geometries with higher pull-off forces under the same stress constraint, using fewer simulations than an approach guided by a surrogate model trained on a substantially larger, fixed dataset.

\begin{figure}[ht]
    \centering
    \includegraphics[width=1\linewidth]{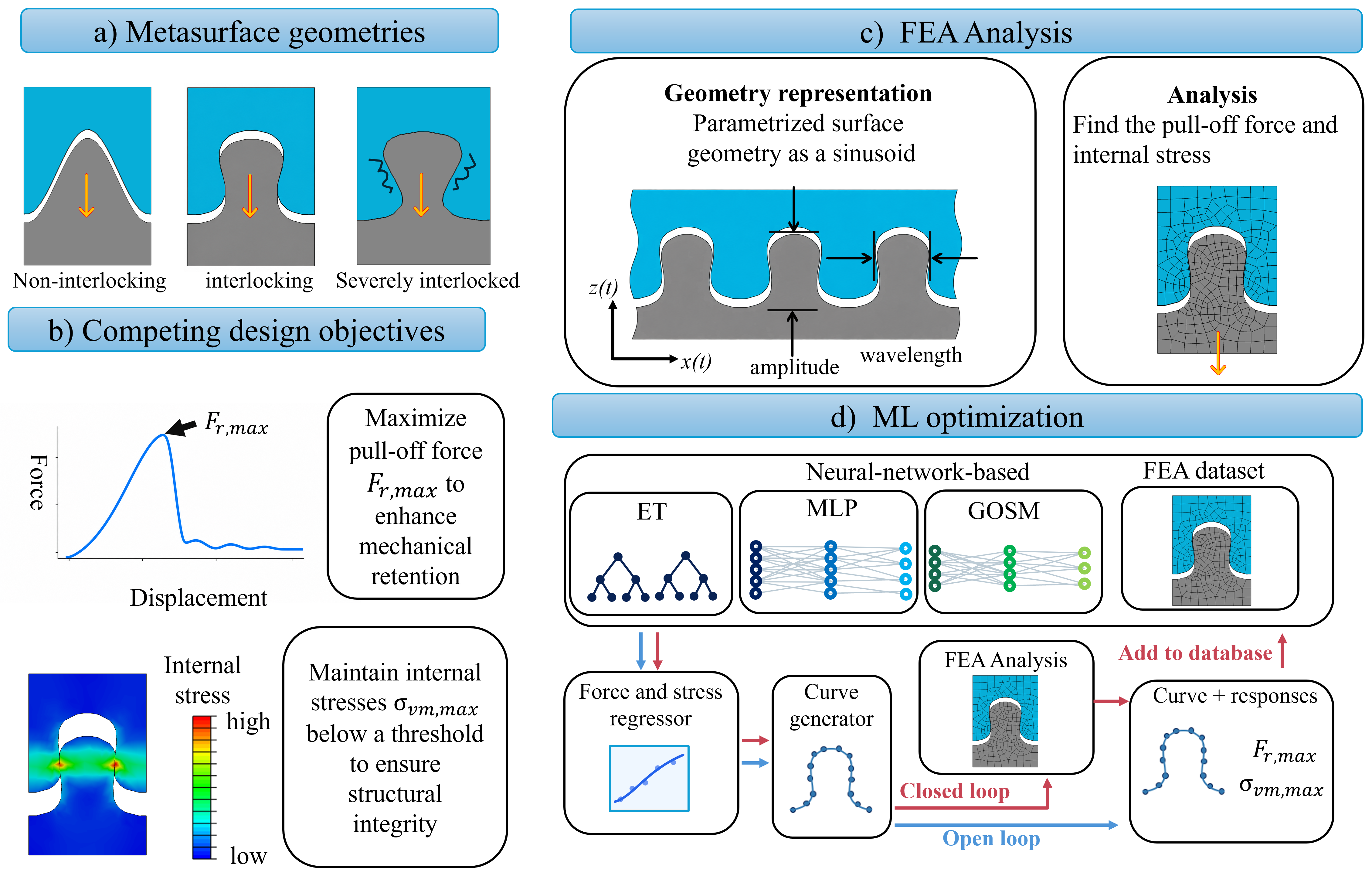}
        \caption{Overview of the proposed interface design framework. (a) Representative self-complementary surface geometries with different degrees of interlocking. (b) Competing design requirements: maximizing pull-off force while maintaining stresses below the material yield threshold. (c) The initial geometry curves are generated by a sinusoidal parametric function presented in Eq. \ref{eq:augmented_curve} and then input into an FEA simulation environment to compute their mechanical responses. Curves and their mechanical responses will serve as the initial training dataset. (d) Geometry optimization framework schematic using three distinct architectures: Extra Trees (ET), Multilayer Perceptrons (MLP), and Geometry Optimization Surrogate Model (GOSM).  We examine two distinct approaches to generating new geometries: a closed-loop approach (shown in red arrows), in which a surrogate model is trained on an initial training dataset, and each new geometry is verified by performing an additional FEA analysis. The open-loop uses regressor heads trained on FEA data to obtain the mechanical response, rather than receiving feedback from FEA analyses of the candidates, but it uses a larger dataset than the closed-loop. This is to examine if iterative FEA feedback performs better than a surrogate model trained on a substantially larger, fixed dataset.}
    \label{fig:intro}
\end{figure}
\FloatBarrier


In this work, we develop a highly automated closed-loop machine learning finite element analysis framework to optimize self-complementary interface geometries to maximize pull-off force while maintaining internal stress below the material yield threshold. An overview of our approach is presented in Figure \ref{fig:intro}. Starting from a small dataset of parametrized geometries inspired by our previous study \cite{Jeske2025Adhesion}, ML surrogate models guide the generation of new candidate geometries beyond the initial parameterization. Selected candidates are evaluated using FEA, and their verified mechanical responses are incorporated into the training dataset to iteratively update the surrogate models. We investigate tree- and neural-network-based architectures, including Extra Trees (ET), multilayer perceptrons (MLP), and a geometry-optimization surrogate model (GOSM), and evaluate their effectiveness for both interlocking and non-interlocking interfaces. We examine how interface geometry affects mechanical retention through geometric interlocking and interfacial adhesion. To assess the benefits of iterative feedback, we compare the closed-loop framework with an open-loop approach employing a surrogate trained on a substantially larger, fixed dataset. This comparison examines whether targeted FEA feedback can improve the performance of geometry optimization and computational efficiency while satisfying mechanical constraints, as shown in Figure~\ref{fig:intro} (d). Together, these contributions provide a data-efficient approach for tailoring interface geometry to improve mechanical retention under stress constraints and explore the importance of interface shape.

\section{Methods}
\subsection{Initial geometry parameterization}
Inspired by our previous work on planar sinusoids in two dimensions~\cite{Jeske2025Adhesion}, we consider a parametric periodic function to represent our geometry. Sinusoidal functions provide smooth, self-complementary interfaces whose geometric features can be systematically varied through a small number of parameters~\cite{koureas2023beam,cavalcanti2019mechanical,wang2025impact}. The interface is defined as

\begin{equation}
\begin{cases}
x(t) &= \ell (t-A\sin(N\pi t)), \\
z(t) &= \ell (\sin\left(\frac{N\pi t}{2}\right)),t\in[-\pi,\pi].
\end{cases}
\label{eq:final_curve}
\end{equation}

\noindent where $\ell = 0.1\,{mm}$ is a characteristic length scale. The parameter $A$ controls the horizontal distortion of the interface. At small $A$, the curve varies gradually in the horizontal direction, whereas increasing $A$ produces steeper sidewalls and can cause the interface to fold backward horizontally. The parameter $N$ controls the spatial frequency of the interface over the prescribed interval; increasing $N$ produces narrower and more closely spaced geometric features.

We select the range of $t$ from $-\pi$ to $\pi$ to obtain a self-complementary design geometry that covers a full period of a sinusoidal function. For the initial design space, $A$ is varied from 0 to 0.42 in increments of 0.01. Values of $A>0.42$ lead the curve to fold backward extensively, resulting in severe distortion of the lower part. $N$ ranges from 1 to 1.4 in increments of 0.1. $N$ controls the number of snap-fit features formed within the selected range $t\in[-\pi,\pi]$. We select $N$ from 1 to 1.4 in increments of 0.1 to obtain one complete feature within this range. Values of $N<1$ do not form a complete feature within the range, whereas values above 1.4 introduce additional features; for example, $N=1.5$ produces two features. These bounds therefore provide a range of smooth self-complementary geometries while avoiding geometries unsuitable for the present snap-fit configuration. The resulting curves are discretized into coordinate pairs and used to construct the FEA models described in Section \ref{sec:fea}. This sinusoidal parameterization defines the initial design space and training geometries; subsequent optimization is not restricted to this parameterization.

\subsection{Cohesive behavior modeling} \label{sec:cohesive}
\begin{figure}[htbp]
    \centering
    \includegraphics[width=1.0\linewidth]{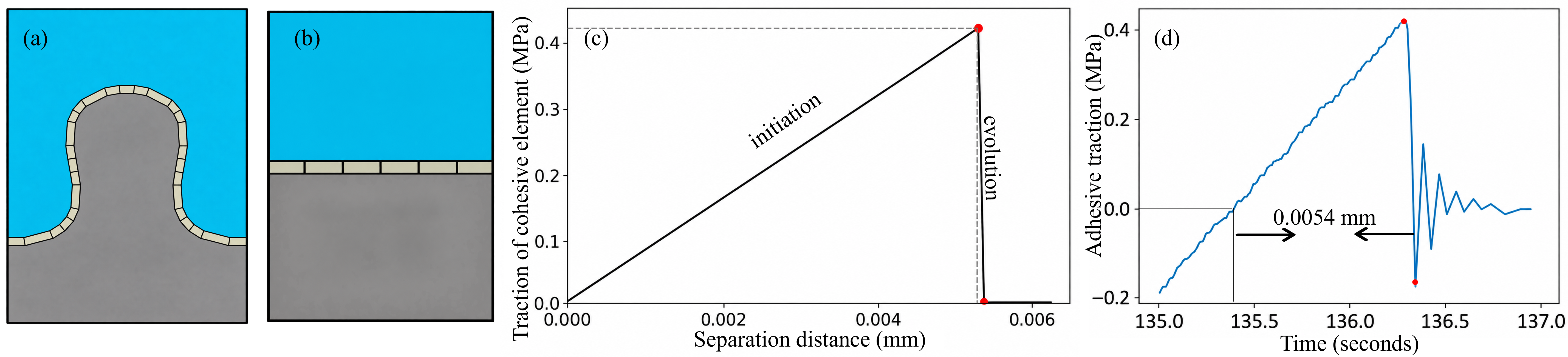}
    \caption{(a) Schematic of the cohesive element layer between parts. (b) Schematic of the cohesive element layer between two parts with a flat interface. (c) Cohesive element traction vs separation distance plot obtained from the experimental data of Jeske et al.~\cite{Jeske2025Adhesion} for two flat surfaces. (d) Adhesive traction against time plot digitized from Jeske et al.}
    \label{fig:cohesive-behavior}
\end{figure}

In this paper, we consider two scenarios: with and without a cohesive layer between two solid parts. When interfacial adhesion is considered, the interface between the upper and lower parts is represented by a cohesive layer using a cohesive-zone formulation. A layer of cohesive elements was introduced along the mating interface, as illustrated in Figure~\ref{fig:cohesive-behavior}(a). For a flat cohesive layer between two solid parts as shown in Figure ~\ref{fig:cohesive-behavior} (b), the cohesive elements follow a traction–separation relationship in which the interfacial traction initially increases linearly with separation as
\begin{equation}
\begin{bmatrix}
t_n \\
t_s
\end{bmatrix}
=
\begin{bmatrix}
K_{nn} & 0 \\
0 & K_{ss}
\end{bmatrix}
\begin{bmatrix}
\delta_n \\
\delta_s
\end{bmatrix},
\label{eq:cohesive_stifness}
\end{equation}
\noindent where $t_n$ and $t_s$ are the normal and shear tractions, respectively, and $\delta_n$ and $\delta_s$ are the corresponding relative displacements across the interface. $K_{nn}$ and $K_{ss}$ are the normal and shear stiffness components, respectively.

Figure~\ref{fig:cohesive-behavior}(c) illustrates the behavior of cohesive elements by plotting the cohesive traction against the separation distance. Starting with the two parts tightly engaged, we apply a ramp displacement, and the cohesive layer tries to hold them together. Therefore, cohesive traction increases during the initial loading stage. We follow the maximum nominal stress criterion, so for each cohesive element, when the magnitude of any traction component ($t_n$ or $t_s$) reaches the nominal stress magnitude, this cohesive element enters the damage evolution process. We assume that damage is completed over a very small additional separation after initiation. After that, this cohesive element is completely damaged and deleted~\cite{abaqus2025_cohesive}.

The cohesive parameters were derived from the experimental measurements reported by Jeske et al.~\cite{Jeske2025Adhesion}. Figure~\ref{fig:cohesive-behavior}(d) presents digitized results from their paper. It plots adhesive traction between parts against time. The adhesive traction takes 0.9 s to increase from zero to the traction threshold (the nominal stress in the FEA model). The separation velocity is $v=0.006 {mm/s}$, so the separation distance during the initiation process is 0.0054 mm. Based on Eq.~\ref{eq:cohesive_stifness}, we calculate the stiffness component of the cohesive layer as $K=\frac{\sigma}{\delta_initial}=\frac{0.42}{0.0054}=77.8\,{N/mm^3}$. We then set the cohesive layer thickness to $h=0.001{mm}$ and obtain the elastic coefficient of the cohesive layer as $E_{cohesion}=Kh=77.8\cdot0.001=0.0778{N/mm^2}$. All cohesive parameters are summarized in Table~\ref{tab:cohesive property}. These parameters were held constant for all geometries so that changes in the predicted pull-off response could be attributed to changes in feature geometry and its interaction with the prescribed interfacial adhesion. 

\FloatBarrier

\begin{table}[htbp]
    \centering
    \caption{Cohesive behavior properties}
    \label{tab:cohesive property}
    \small
    \begin{tabular}{@{}lcc@{}}
        \toprule
        Property & Value & Unit \\
        \midrule
        Nominal stress & 0.42 & MPa \\
        Failure displacement & $2.4 \times 10^{-5}$ & mm \\
        Normal and shear elastic coefficient of the cohesive layer & 0.0778 & $\mathrm{N/mm^2}$ \\
        Cohesive layer thickness & $1 \times 10^{-3}$ & mm \\
        Normal and shear cohesive stiffness component& 77.8 & $\mathrm{N/mm^3}$ \\
        \bottomrule
    \end{tabular}
\end{table}

\FloatBarrier

\subsection{Finite element modeling}\label{sec:fea}
We assume a symmetric boundary condition and examine a single feature of the entire periodic assembly for computational efficiency, as shown in Figure~\ref{fig:intro} (c). Finite element analyses were performed using Abaqus~\cite{abaqus2024}, with Python scripts used to automate geometry generation, model setup, simulation, and extraction of the mechanical responses. We employ a two-dimensional model with an out-of-plane thickness of $1 mm$. The geometry of each feature is defined by the sinusoids presented in Eq.~\ref{eq:final_curve}, and the height and width of the simulation cell are $0.4 mm$ and $0.3 mm$, respectively. We set Young's modulus to $253$ MPa and Poisson's ratio to 0.5 for the two solid parts. A time-implicit quasi-static approach with automatic incrementation is used to avoid inertial effects and preserve simplicity. A four-node, full-integration, bilinear plane-stress quadrilateral element (CPS4) is used to mesh the solid parts as shown in Figure \ref{fig:intro} (c). When interfacial adhesion is considered, a four-node two-dimensional cohesive element (COH2D4) is used to model the cohesive layer between the parts as shown in Figure \ref{fig:cohesive-behavior} (a). We set the mesh size to $0.035 mm$ for the two solid parts and the cohesive layer to ensure uniform element distribution and comparable mesh sizes across the parts and the cohesive layer. This produces 29-33 cohesive elements in the cohesive layer. Moreover, given that the two parts will contact during disengagement, we set the normal behavior to hard contact and the tangential behavior to frictional contact with a friction coefficient of 0.2, based on our previous work~\cite{Jeske2025Adhesion}.

The top edge of the upper part is fixed, and the two sides of both parts have horizontal displacement constraints to ensure symmetry and periodicity of the feature. A ramp displacement was then applied vertically to the bottom edge of the lower part. This process is assumed to be slow and gradual. Therefore, no inertial effects are considered. A downward vertical displacement of $0.25 $mm is applied to completely separate the engaged features. The pull-off force and effective stress throughout the solid parts were recorded throughout the displacement history. Geometric nonlinearity (NLGEOM) was enabled to account for the large deformation occurring during engagement and disengagement.

\subsection{Mechanical performance metrics and design constraints} \label{sec:performance}
The mechanical performance of each geometry is characterized using two quantities: the maximum pull-off force and the maximum effective stress. During the prescribed disengagement process, the vertical pull-off force $F_r$ is recorded as a function of displacement. In this paper, we denote the mechanical responses by $F_{r}$ and $\sigma_{vM}$ for the corresponding design. The maximum magnitude of the pull-off force encountered during disengagement is called the maximum pull-off force $F_{r,max}$ and is used to measure the force-withstanding capability of the design geometry. The structural integrity is evaluated using the von Mises stress in the two solid parts. The maximum magnitude of von Mises stress attained during the disengagement process over all elements of the two solid parts ($\sigma_{vM,max}$) is compared with the material's yield stress ($\sigma_y=25$ MPa)~\cite{Jeske2025Adhesion}. A geometry is considered mechanically safe when $\sigma_{vM,max} < \sigma_y$. The von Mises stress is obtained by
\begin{equation}
\sigma_{\mathrm{vM}} =
\sqrt{
\frac{1}{2}
\left[
(\sigma_1-\sigma_2)^2
+
(\sigma_2-\sigma_3)^2
+
(\sigma_3-\sigma_1)^2
\right]
},
\label{eq:von-mises}
\end{equation}

\noindent where $\sigma_1$ is the maximum principal stress, $\sigma_2$ is the intermediate principal stress, and $\sigma_3$ is the minimum principal stress.

\subsection{Initial training dataset generation}
This paper aims to use a machine learning model to guide the optimization process. To generate training data with good geometric diversity, the sinusoidal geometry defined in Eq.~\ref{eq:final_curve} is perturbed by introducing an additional term $P_1\sin(\pi\xi)$ in the vertical coordinate. The term associated with $P_1$ forms a single central bulge over the normalized interval \(\xi\in[0,1]\). Thus, the final curve can be written as
\begin{equation}
\begin{aligned}
x(t) &= \ell (t-A\sin(N\pi t)), \\
z(t) &= \ell (\sin\left(\frac{N\pi t}{2}\right)+P_1\sin(\pi\xi)), \qquad \xi\in[0,1].
\end{aligned}
\label{eq:augmented_curve}
\end{equation}
The normalized coordinate $\xi$ is the normalized position along the parameterized interval: \(\xi=\frac{t-t_{\mathrm{start}}}{t_{\mathrm{end}}-t_{\mathrm{start}}}\). Thus, $t$ parametrizes the original curve, while \(\xi\in[0,1]\) specifies the normalized position along the selected segment. $P_1$, taking the values 0, 0.1, and 0.2, is the coefficient of the perturbation term. The case $P_1=0$ recovers the original geometry defined in Eq.~\ref{eq:final_curve}, while increasing $P_1$ progressively modifies the interface shape. The term $P_1\sin(\pi\xi)$ introduces a single central bulge that is zero at both endpoints of the selected interval. Varying $P_1$ changes the amplitude of this bulge, modifying the vertical profile without changing the horizontal coordinates. The introduction of $P_1$ is expected to help the model learn how vertical changes in shape affect the mechanical responses. The perturbation amplitude \(P_1\) was intentionally limited to generate modest variations around the initial sinusoidal geometries, providing a controlled starting dataset from which the optimization framework could explore more general surface configurations. Combining the 43 values of $A$, five values of $N$, and three values of $P_1$ produces 645 initial training geometries. Each geometry is evaluated using the FEA model described in Sections~\ref{sec:fea}--\ref{sec:performance} to obtain its maximum pull-off force, $F_{r,max}$, and maximum von Mises stress, $\sigma_{vM,max}$. The resulting geometry–response pairs constitute the initial training dataset used to train the surrogate models described in Section~\ref{sec:surrogate}.

\subsection{Surrogate models} \label{sec:surrogate}
Three surrogate models with different architectures are considered to learn the relationship between interface geometry and the mechanical responses obtained from FEA. The models are trained to predict the maximum pull-off force, $F_{r,max}$, and maximum von Mises stress, $\sigma_{vM,max}$, which respectively define the objective and constraint of the geometry-optimization problem. The three surrogate models are built using Extremely Randomized Trees (ET), a multilayer perceptron (MLP), and a geometry-optimization surrogate model (GOSM). ET and MLP are implemented using scikit-learn 1.7.2~\cite{scikit,sklearn_extra_trees,sklearn_mlp}. ET uses a tree-based ensemble~\cite{ExtraTrees}, and MLP uses a neural network~\cite{MLPregressor}. GOSM is custom-built and implemented using PyTorch~\cite{2019pytorch}. The three surrogate models differ in their architectures, geometric representations, and approaches to assessing a candidate's feasibility, as described below.

\begin{figure}[ht]
    \centering
    \includegraphics[width=0.8\linewidth]{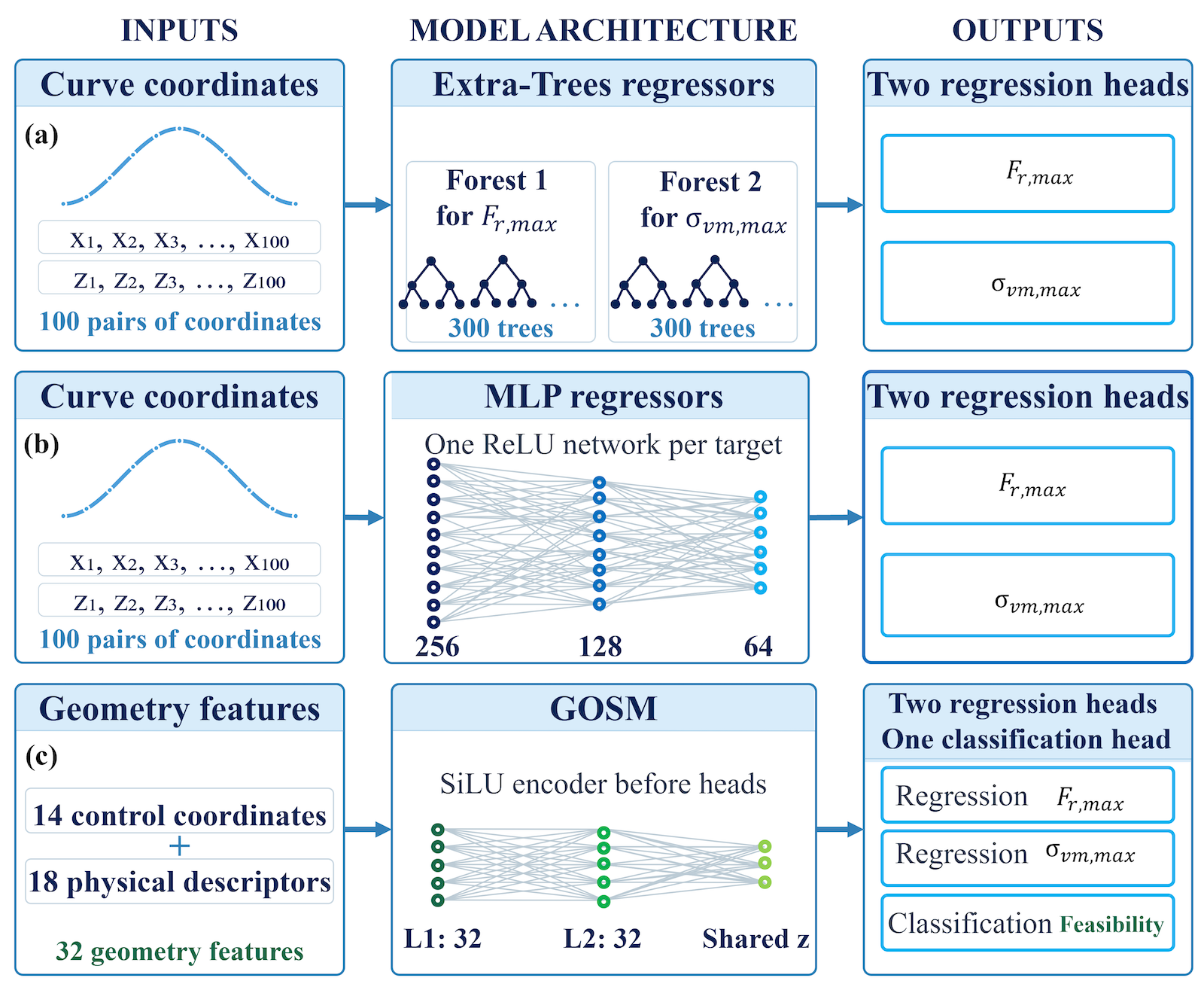}
    \caption{The architecture of each ML model. (a) Two independent 300-tree extra trees regressors using 100 pairs of coordinates to predict the maximum pull-off force ($F_{r,max}$)  and maximum von Mises stress ($\sigma_{vM,max}$). (b) Two independent multilayer perceptrons use the same inputs as (a), with a 256--128--64 neuron backbone for each response. (c) GOSM uses 32 geometry features as inputs, which are 14 control coordinates and 18 physical descriptors, with a shared 32--32 SiLU encoder and 3 separate heads for $F_{r,max}$, $\sigma_{vM,max}$, and feasibility classification.}
    \label{fig:architecture}
\end{figure}
\FloatBarrier

ET is used as a tree-based ensemble surrogate model, and Figure~\ref{fig:architecture}(a) presents the architecture of the ET scheme. Each geometry is represented by 100 pairs of coordinates along the interface, providing a common geometric representation for the initial and subsequently generated candidate curves. Two separate regressors are trained to predict $F_{r,max}$ and $\sigma_{vM,max}$, with each regressor consisting of 300 randomized decision trees. Verification of the performance of the 300-tree architecture is provided in the supplementary materials Section 2. The number of features considered per split is set to "sqrt", the maximum tree depth is 25, and the minimum number of samples per leaf is set to 2. The following settings use the default values of ExtraTreesRegressor ensemble ~\cite{sklearn_extra_trees}. The ET model retains the default squared-error split criterion, a minimum of two samples per split, disabled bootstrap sampling, unlimited leaf nodes, and zero thresholds for the minimum weighted leaf fraction, impurity decrease, and cost-complexity pruning.

The MLP uses the same geometry representation and target responses as ET, enabling a direct comparison between tree-based and neural-network-based surrogate architectures. As shown in Figure~\ref{fig:architecture}(b), the MLP implemented in scikit-learn~\cite{sklearn_mlp} has the same inputs and outputs as ET but uses a different architecture. Each geometry is represented by 100 coordinate pairs. This neural-network-based architecture has 256 neurons in the first hidden layer to learn combinations of the coordinates. The second layer has 128 neurons to compress these patterns into more important geometric features, and the third layer has 64 neurons to further condense the information, forming a gradually narrowing architecture that balances representation capacity and computational cost for the final prediction. Verification of the performance of the 256--128--64-neuron architecture is provided in the supplementary materials Section 2. The maximum number of epochs is 5,000, and training may stop early with an early-stopping patience of 200 epochs. The train:validation:test split ratio is $68\%:12\%:20\%$. The following settings use the default values of MLPRegressor perceptron~\cite{MLPregressor}. Each hidden layer is followed by a ReLU activation. The Adam optimizer is used. The initial learning rate is $10^{-3}$. Standardization is used through scikit-learn's StandardScaler~\cite{scikit}. The dataset first reserves $20\%$ for testing, and then MLP reserves $15\%$ of the remaining $80\%$ for early stopping. The loss function is squared-error loss with L2 regularization, and the regularization strength is set to $10^{-4}$.

We additionally develop GOSM, which is an ensemble of compact, geometry-feature-based, multi-task neural networks. Unlike ET and MLP, which operate directly on densely sampled curve coordinates, GOSM represents each candidate using 32 input features consisting of 14 individual coordinate values from 7 pairs of control-coordinates and 18 geometric descriptors, as shown in Figure~\ref{fig:architecture}(c) and Table 1 in the supplementary materials Section 1 . Compared to coordinates-only input in MLP and ET models, geometric descriptors can carry more physical information and geometric features such as height and curve length, assisting the surrogate model to better understand the mechanics of the problem. The GOSM architecture uses a shared 32--32 SiLU encoder with three output heads. In addition to the regression heads for $F_{r,max}$ and $\sigma_{vM,max}$, a feasibility-aware head is added to predict the simulation feasibility of a new candidate. When a candidate is successfully generated and simulated by Abaqus, it will be labeled "feasible", while a candidate that fails the simulation will be labeled "infeasible" (such as the severely interlocked geometry presented in Figure \ref{fig:intro} (a)). The feasibility-aware head is updated iteratively using combinations of 32 geometric features and their verified outputs (feasible or infeasible). Infeasible cases include extremely non-smooth geometries, a lower-part head that is too large to disengage, and other cases with a high probability of FEA simulation failure. Candidates assigned an infeasibility probability of at least 95\% are excluded from subsequent FEA evaluation. This added classification head helps the surrogate model to learn infeasible geometry and reduce the chance of generating infeasible geometry.

\subsection{Candidate geometry generation}
Because the surrogate models predict mechanical responses for a prescribed geometry rather than directly generating new geometries, a separate candidate generator is introduced to explore the design space during optimization. The curve generator begins with seven pairs of discrete control coordinates (Eq.~\ref{eq:control_locations}) from the safe seed curve with the highest $F_{r,max}$ among the curves in the initial training dataset whose $\sigma_{vM,max}$ is below the yield stress. First, a curve is evenly divided: 

\begin{equation}
\left\{s_0,s_1,\ldots,s_6\right\}
=
\left\{0,\frac{1}{6},\frac{2}{6},\ldots,1\right\}.
\label{eq:control_locations}
\end{equation}

\noindent where $s\in[0,1]$ is the normalized arc-length coordinate, defined as the arc length measured from the starting point divided by the total curve length. The seven control points divide the curve into six equal arc-length segments.

\begin{equation}
\begin{aligned}
\Delta x_{(s0)},\Delta x_{(s1)},\ldots,\Delta x_{(s6)},\\
\Delta z_{(s0)},\Delta z_{(s1)},\ldots,\Delta z_{(s6)}.
\end{aligned}
\label{eq:control_displacements}
\end{equation}

The piecewise cubic Hermite interpolating polynomial (PCHIP) method can produce a smooth curve that passes through all control points. It preserves the curve shape, avoiding artificial peaks, dips, or overshoot between points~\cite{fritsch1984method}. Thus, we use PCHIP to interpolate the discrete control-point displacements and then construct functions:

\begin{equation}
\begin{aligned}
\Delta x(s)
&=
\operatorname{PCHIP}
\left(
\left\{(s_i,\Delta x_i)\right\}_{i=0}^{6}
\right),\\
\Delta z(s)
&=
\operatorname{PCHIP}
\left(
\left\{(s_i,\Delta z_i)\right\}_{i=0}^{6}
\right),
\qquad s\in[0,1].
\end{aligned}
\label{eq:pchip_displacements}
\end{equation}

The interpolated displacement functions are added to the seed curve to obtain the candidate geometry:

\begin{equation}
\begin{aligned}
x_{\mathrm{candidate}}(s)
&=
x_{\mathrm{seed}}(s)+\Delta x(s),\\
z_{\mathrm{candidate}}(s)
&=
z_{\mathrm{seed}}(s)+\Delta z(s),
\qquad s\in[0,1].
\end{aligned}
\label{eq:candidate_curve}
\end{equation}

The endpoint displacements are fixed at zero:

\begin{equation}
\Delta x_{s0}=\Delta x_{s6}=0,
\qquad
\Delta z_{s0}=\Delta z_{s6}=0.
\label{eq:fixed_endpoint_displacements}
\end{equation}

Finally, the candidate curve is interpolated and resampled as 100 coordinate pairs for input to MLP and ET, using the same sampling procedure as for the initial curves. The five pairs of free control points can move in both the horizontal and vertical directions, giving ten displacement variables, while the two endpoints remain fixed. The curve seed is updated whenever an FEA-verified candidate is feasible and has a higher pull-off force, rather than automatically after every iteration.

\subsection{closed-loop FEA–verified ML optimization framework}
\begin{figure}[ht]
    \centering
    \includegraphics[width=1\linewidth]{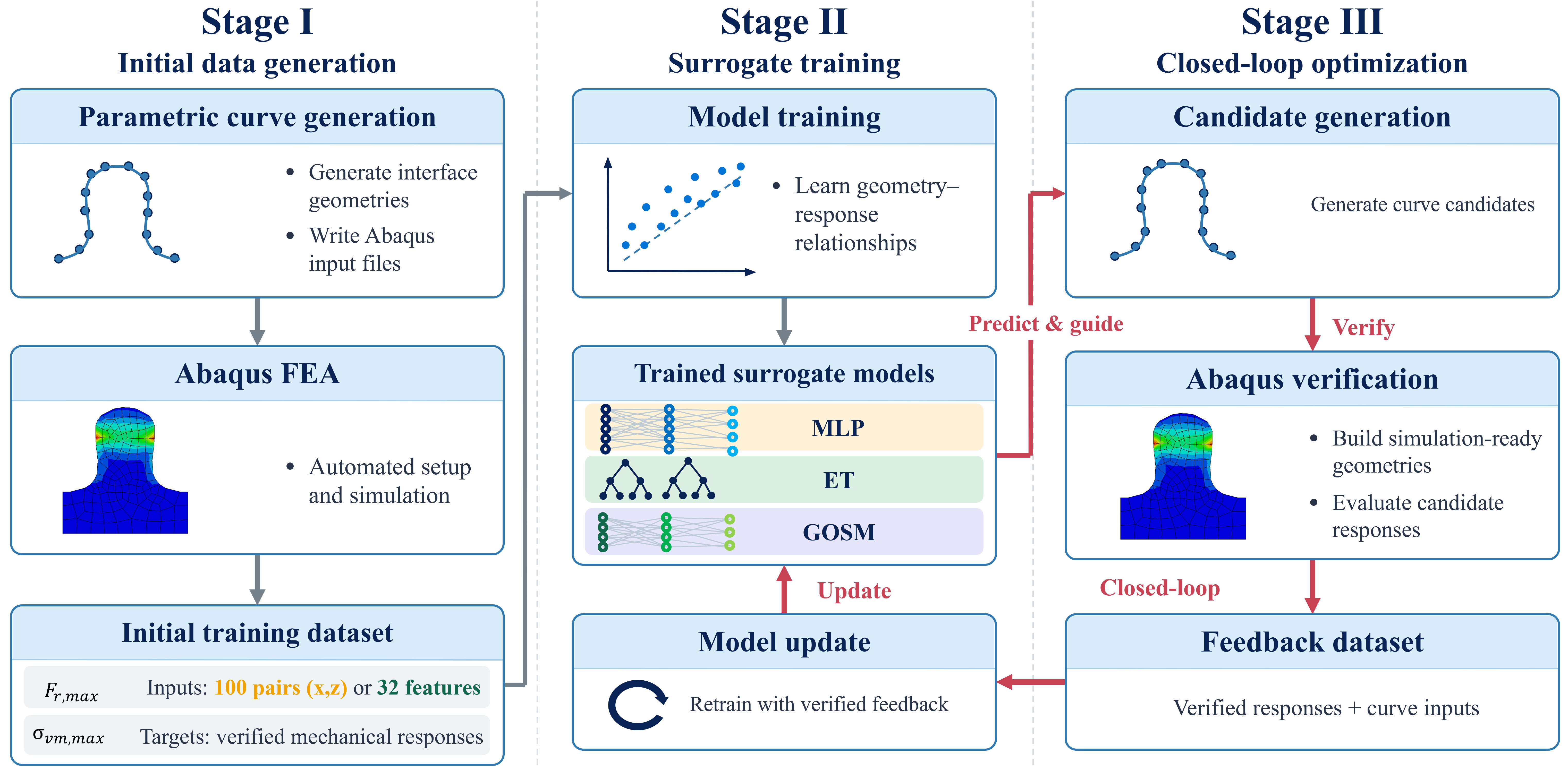}
        \caption{The flowchart of the CL-VSM framework. The inputs of GOSM are highlighted in green color, and the inputs of ET and MLP in orange color. Initial curves are obtained from the parametric function, and FEA is used to compute their mechanical response. The curves and their mechanical response are used as the initial training dataset to train a surrogate model. Curve candidates are generated by the curve generator under the guidance of a pre-trained surrogate model using a regressor to predict their mechanical response. Then the candidate curve is analyzed using FEA to compute its actual mechanical response. Each curve candidate and its mechanical response will be used to improve the surrogate model's training. This closed loop is shown by the red arrows in the flowchart.}
    \label{fig:framework}
\end{figure}

Figure~\ref{fig:framework} illustrates the workflow of the closed-loop FEA-Verified Surrogate Model (CL-VSM). Starting from the engaged configuration of the features, the initial curves are generated using a parametric sinusoidal function, and analyzed in the Abaqus FEA environment to export their mechanical responses including ($F_{r,max}$ and $\sigma_{vM,max}$). These curves and their mechanical responses are used as an initial training dataset. CL-VSM then enters a closed-loop optimization process, as indicated by the red arrows. For each iteration, the surrogate model guides the curve generator to generate 3 candidates, which are then input into Abaqus to verify their actual mechanical responses (presented in stage \(\mathrm{III}\)), and the 3 candidates with their verified mechanical responses are then fed back to the surrogate models. The surrogate model then learns from the feedback and updates itself, and the curve generator generates 3 more candidates guided by the updated surrogate model. The final goal of CL-VSM is to find a curve whose geometry has an $F_{r,max}$ as large as possible, while its $\sigma_{vM,max}$ must be smaller than the yield stress. Under the condition that the magnitude of $\sigma_{vM,max}$ is less than the yield stress, we call the feature with the highest $F_{r,max}$ from the initial training dataset "initial best-performing design". Under this yield-stress constraint, if the CL-VSM finds a curve whose $F_{r,max}$ is greater than the $F_{r,max}$ of the initial best-performing design, we confirm that it has successfully optimized the geometry of the design. Finally, 40 iterations are completed.

\FloatBarrier

\section{Results and discussion}
\subsection{Mechanical characterization of the sinusoids using FEA simulation}
\begin{figure}[ht]
    \centering
    \includegraphics[width=1\linewidth]{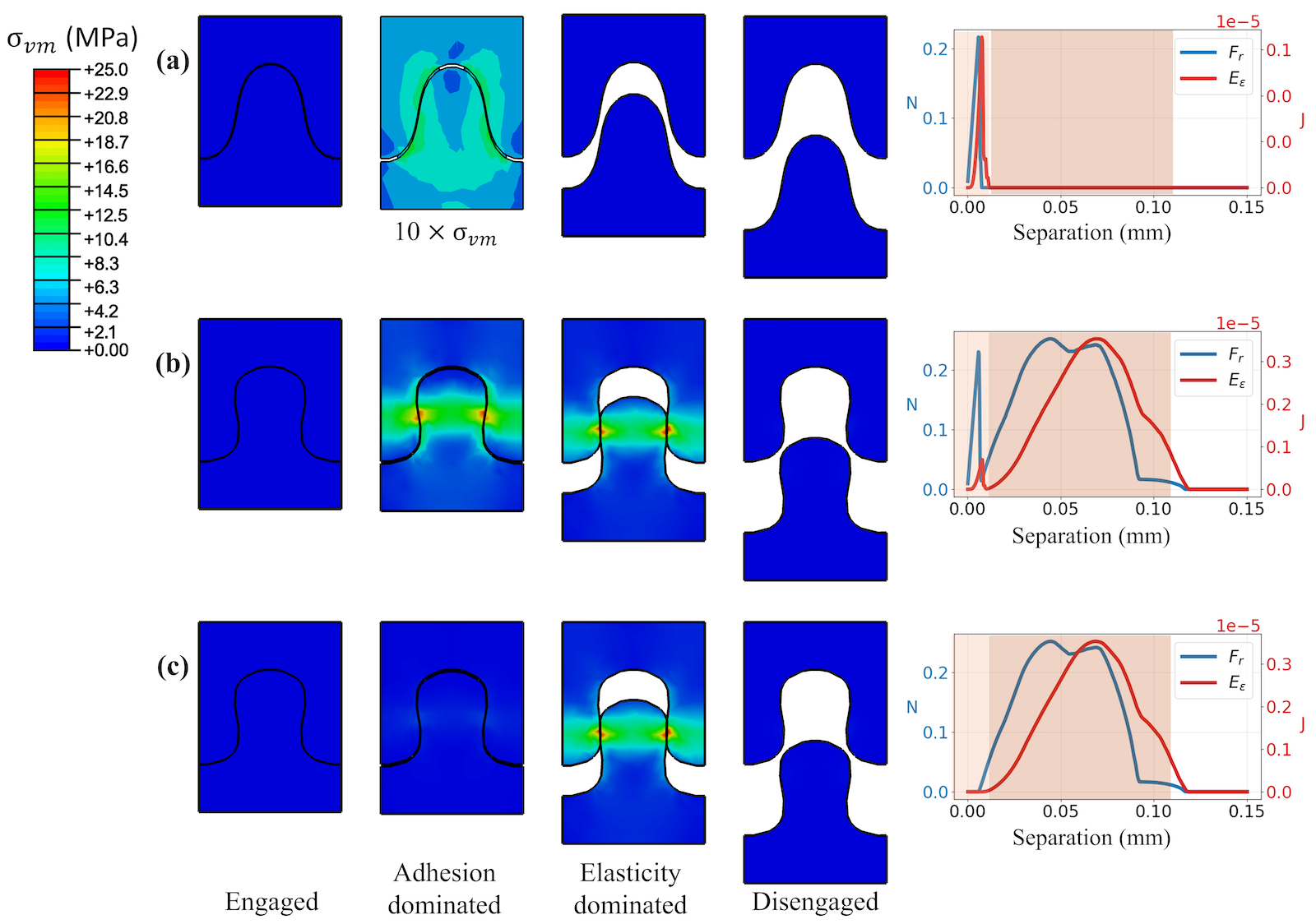}
        \caption{Disengagement processes and plots of pull-off force $F_r$ and strain energy $E_\epsilon$ against separation distance. Adhesion-dominated and elasticity-dominated regions are represented by light and dark orange, respectively, on the plots. (a) Non-interlocking feature with a cohesive layer. The cohesive layer represents an adhesive interface between the two solid parts and resists disengagement, generating a pull-off force and stresses, as shown in the first row and second column (note the 10x scaling factor for enhanced visualization). The two solid parts do not contact each other after the initial match, so there is no elastic deformation due to geometric interlocking during disengagement. (b) Interlocking feature with a cohesive layer. The two solid parts first experience adhesive resistance, then contact, resulting in elastic deformation of both. Both stages, involving cohesive and elastic behaviors, produce mechanical responses. (c) Interlocking feature without a cohesive layer. The two parts contact during disengagement, resulting in elastic deformation and mechanical responses.}
    \label{fig:process_plot}
\end{figure}

Figure~\ref{fig:process_plot} presents the disengagement process of the snap-fit assemblies investigated in this study and their pull-off force $F_r$ and strain energy $E_\epsilon$ against separation distance. Figures~\ref{fig:process_plot}(b) and (c) have geometries based on Eq.~\ref{eq:augmented_curve} with $A=0.32$, $N=1.4$ and $P_1=0$, and their geometries are wider at the head region and narrower at the base region. We call this an interlocking design because the two parts can remain engaged even without an external hold or interfacial adhesion. The colored contour represents the effective stress distribution within the sample at various stages of its disengagement process. If a cohesive layer is present in the model (Figure~\ref{fig:process_plot}(b)), an initial peak in $F_r$ and $E_\epsilon$ is observed, as seen in the adhesion-dominated stage. Further displacement reveals a secondary peak arising from the material's elastic properties (the elasticity-dominated stage).

Figure~\ref{fig:process_plot}(a) illustrates an additional case with its $F_r$ and $E_\epsilon$ plots against separation. Figure~\ref{fig:process_plot}(a) has geometry based on Eq.~\ref{eq:augmented_curve} with $A=0.2$, $N=1.0$ and $P_1=0$ and presents a feature whose lower part is narrower at the head region and wider at the base region. We call this a non-interlocking design because the two parts cannot remain engaged without an external constraint or a cohesive layer between them.

\FloatBarrier

The self-complementary geometries considered in this study can exhibit pull-off force through geometric interlocking, interfacial adhesion, or a combination of both mechanisms. As illustrated in Figure~\ref{fig:process_plot}(a), non-interlocking geometries cannot provide geometric resistance during disengagement and therefore allow the contribution of interfacial adhesion to be examined separately. In contrast, interlocking geometries mechanically interlock during separation and can generate a pull-off response even in the absence of cohesive interactions. Simulations with and without the cohesive layer are therefore considered to distinguish the contributions of geometric interlocking and interfacial adhesion. These response metrics subsequently define the geometry optimization problem: maximizing $F_{r,max}$ while ensuring that $\sigma_{vM,max}$ remains below the material yield stress.

\begin{figure}[ht]
    \centering
    \includegraphics[width=1\linewidth]{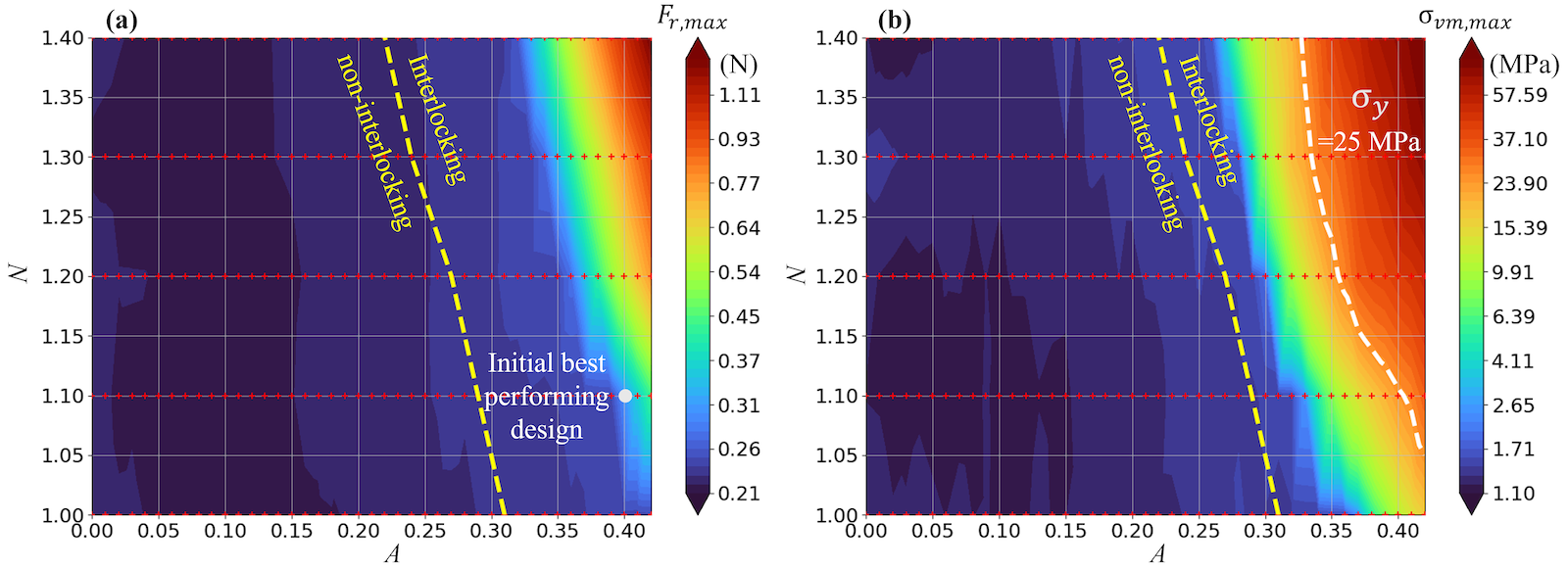}
        \caption{Distributions of (a) maximum pull-off force $F_{r,max}$ and (b) maximum von Mises stress $\sigma_{vM,max}$ across the design space defined by $A$ and $N$, averaged over the sampled $P_1$ values at each $(A,N)$ combination, based on the initial training dataset. Both responses increase markedly as $A$ and $N$ increase. Red spots mark the sampled parameter combinations modeled by FEA. The white spot in (a) highlights the selected initial best-performing design at $A=0.40$ and $N=1.10$. The white dashed line in (b) highlights the threshold yield stress. The transition between non-interlocking features and interlocking features as $A$ and $N$ vary is represented by the yellow dashed line.}
    \label{fig:A_N_contour}
\end{figure}

The sinusoid geometries explained by Eq.~\ref{eq:augmented_curve} were modeled using an FEA environment with $A$ ranging from 0 to 0.42 in intervals of 0.01, $N$ ranging from 1 to 1.4 in intervals of 0.1, and $P_1$ taking the values 0, 0.1, and 0.2. This resulted in 645 FEA models, each with its unique mechanical response. Figure~\ref{fig:A_N_contour} presents the initial training dataset distributions of the max pull-off force $F_{r,max}$ in (a) and the maximum stress $\sigma_{vM,max}$ in (b). The color contours present the magnitudes of the mechanical responses. As $A$ and $N$ increase, both mechanical responses increase. The minimum magnitudes of the mechanical responses are not zero because a cohesive layer exists between the parts. Starting from the lowest $A$ and lowest $N$, the mechanical responses increase gently because increases in $A$ and $N$ can increase the curve length; a longer curve increases the contact length, resulting in a higher max pull-off force under the same cohesive properties. For $A>0.3$ and $N> 1.1$, a sharp increase in the pull-off force and the stresses is observed. This indicates that the interface evolves into an interlocking shape that gives rise to elastic forces rather than an adhesive response.

\FloatBarrier

\subsection{CL-VSM results} \label{sec:CL-VSM results}
  For fixed cohesive properties and separation distance, the mechanical responses associated with cohesive behavior depend on the interface contact length, which is constrained by the FEA setup and cannot increase indefinitely. On the contrary, elastic deformation can produce much higher mechanical responses because of the interlocking structure. Under our current material yield stress setting (25 MPa), the maximum magnitudes of the mechanical responses caused by elasticity are much more pronounced than those caused by the cohesive layer. On the other hand, the cohesive layer is completely damaged and removed when the elasticity-dominated stage begins since the cohesive failure displacement is much smaller than the separation distance at which elastic deformation starts. Thus, elasticity determines the maximum magnitudes of the mechanical responses under the current assumption. Cases in Figure~\ref{fig:process_plot}(b) and Figure~\ref{fig:process_plot}(c) produce very similar $F_{r,max}$, $\sigma_{vM,max}$ and final geometries, which verifies this.

\begin{figure}[ht]
    \centering
    \includegraphics[width=1\linewidth]{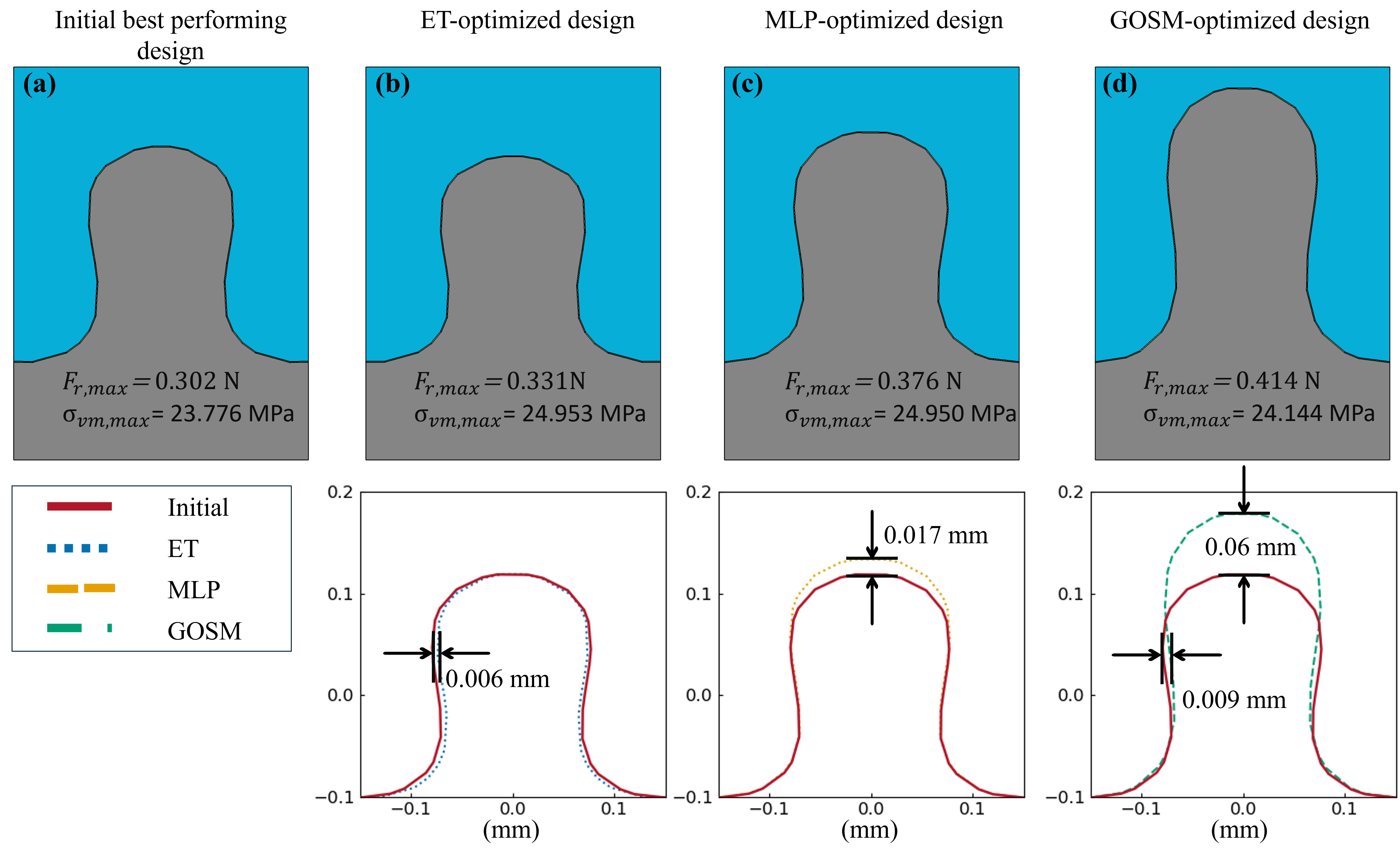}
        \caption{(a) Initial best-performing design from the initial training dataset. Above: Optimized designs obtained by ET (b), MLP (c), and GOSM (d). Below: Comparisons between the initial best-performing design and the optimized design.}
    \label{fig:result}
\end{figure}

Therefore, we limit the discussion to only Figure~\ref{fig:process_plot}(b) case. The initial training dataset consists of curves and their $F_{r,\max}$ and $\sigma_{vM,max}$ shown in Figure~\ref{fig:A_N_contour}. They are used to train three surrogate models in CL-VSM by searching for better-performing geometries beyond the sinusoidal function. After 40 iterations, all three architectures successfully found optimized geometries separately, and their comparisons and mechanical responses are presented in Figure~\ref{fig:result}. Figure~\ref{fig:result}(a) presents the initial best-performing design with $A=0.4$, $N=1.1$, and $P_1=0.2$. It produces a $\sigma_{vM,max}$ of 23.776 MPa and $F_{r,\max}$ of 0.302 N. Figures~\ref{fig:result}(b), (c), and (d) present the optimized designs obtained using the ET, MLP, and GOSM architectures, respectively (above), and comparisons between the curves of the initial best-performing design and the best-performing designs optimized by the framework using each architecture (below). 

\FloatBarrier

All three surrogate models identified geometries with improved pull-off force. GOSM achieves the best performance in this optimization problem, followed by MLP and ET. The shape of the ET-optimized curve is close to the initial best-performing design, but MLP-optimized and GOSM-optimized designs present different curve shapes, as presented in Figure~\ref{fig:result}(b), (c), and (d). The ET-optimized design shows a 9.60\% improvement of $F_{r,\max}$, from 0.302 N to 0.331 N. But tree-based models are strongly tied to the response values present in the training data. Wang et al. and Korff et al. also reported concerns that tree-based models have limited extrapolation ability~\cite{wang2024extrapolation,vonkorff2022limits}. These results are consistent with the limited extrapolation capability of the tree-based surrogate. However, the surrogate model must guide the curve-generation scheme to improve the model's extrapolation ability and identify better-performing geometries beyond the initial training dataset's range. Thus, neural-network-based architectures are considered. 
The MLP-optimized design shows better results, with an $F_{r,\max}$ improvement of 24.50\% (from 0.302 N to 0.376 N). Compared to the ET-optimized design and the initial best-performing design, the MLP-optimized design exhibits a higher head region, as shown in Figure~\ref{fig:result}(c). This result shows that models with neural-network-based architectures may perform better at extrapolating during geometry search.

Coordinate-only inputs may introduce redundancy and noise, reducing the framework's efficiency and the model's prediction accuracy. On the other hand, both models spend time on infeasible geometries, which decreases the framework's efficiency. To incorporate explicit geometric information and avoid unnecessary FEA evaluations of geometrically infeasible candidates, we also develop GOSM, an ensemble of compact, geometry-feature-based, multi-task neural networks. The GOSM-optimized design shows a 37.09\% increase in $F_{r,\max}$ (from 0.302 N to 0.414 N). Compared to the initial best-performing design, the GOSM-optimized design has a larger head region and a narrower neck region, resulting in a more pronounced interlocking geometry, as shown in Figure~\ref{fig:result}(d). Moreover, the GOSM-optimized design presents the lowest $\sigma_{\mathrm{vM},\max}$ of the three optimized designs. Although minimizing $\sigma_{\mathrm{vM},\max}$ is not an optimization objective, a lower value provides a larger safety margin below the yield stress. 

\subsection{CL-VSM results for non-interlocking geometries} \label{sec:CL-VSM non-interlockingresults}
\begin{figure}[ht]
    \centering
    \includegraphics[width=1\linewidth]{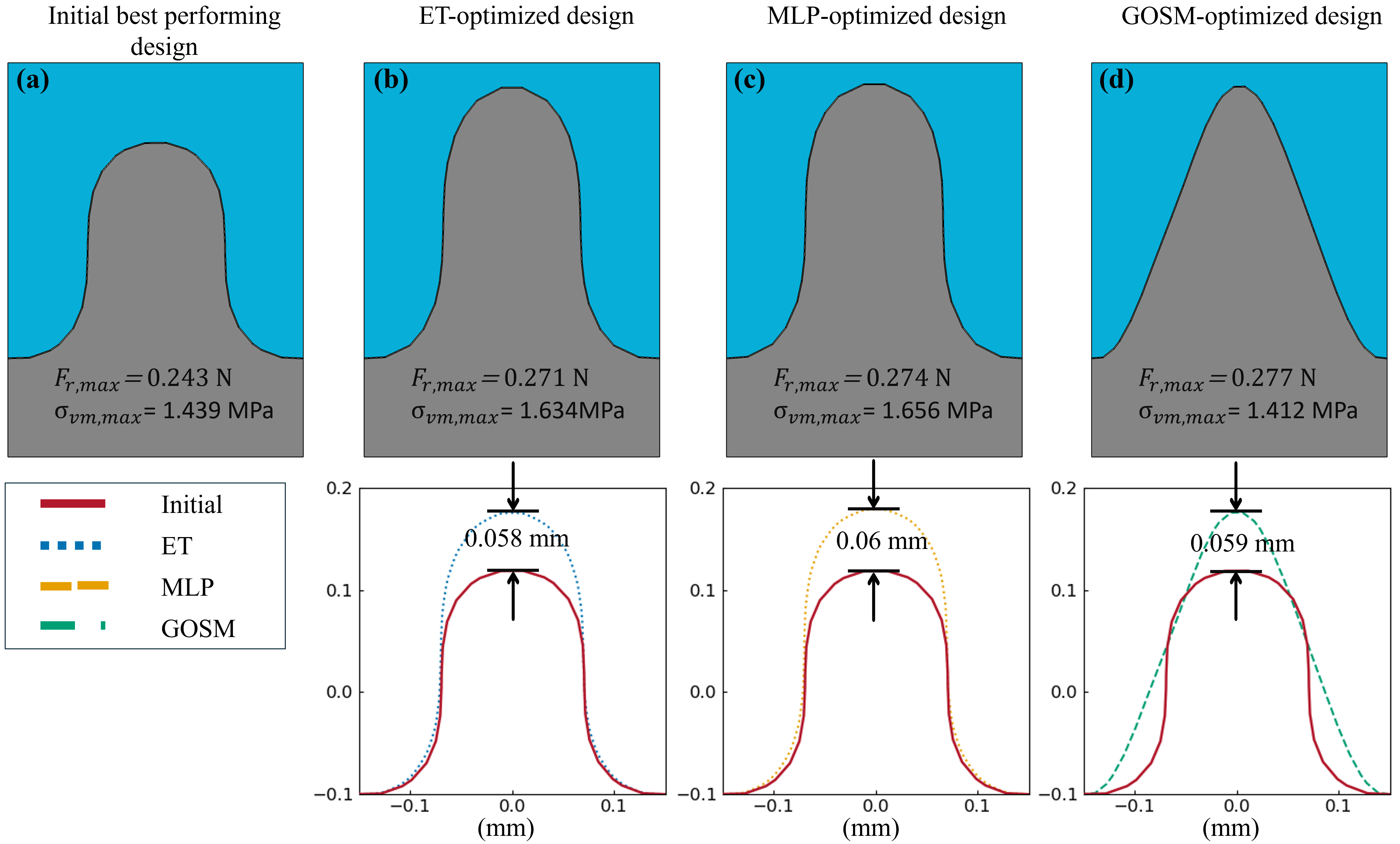}
        \caption{Comparison of the pull-off force and maximum stress for the non-interlocking geometries obtained by different methods. (a) Initial best-performing design from the filtered initial training dataset. Above: best- performing designs obtained by ET (b), MLP (c), and GOSM (d). Below: Comparisons between the initial best-performing design and the optimized design.}
    \label{fig:result_widerbase}
\end{figure}

To verify our CL-VSM's performance in a cohesive behavior scenario, we only allow non-interlocking designs (Figure~\ref{fig:process_plot}(a)) for both initial training and the iteration process by requiring the horizontal $x$-coordinates of the left half of the curve to increase monotonically from the base to the head. So the base must be wider than the head. This filter keeps 171 curves and their corresponding mechanical responses from the initial training dataset (645 cases). A cohesive layer is introduced between the upper and lower parts, as shown in Figure~\ref{fig:process_plot}(a). Then we run CL-VSM with models of three architectures (ET, MLP, and GOSM), keeping all other settings unchanged. Additionally, the non-interlocking scenario without a cohesive layer will not be discussed, as it provides no mechanical resistance during disengagement. Figure~\ref{fig:result_widerbase} presents the optimization results for the non-interlocking scenario using CL-VSM. Figure~\ref{fig:result_widerbase}(a) presents the design defined by the initial best-performing design with $A=0.31$, $N=1.0$, and $P_1=0.2$ from the filtered initial training dataset. It produces a $\sigma_{vM,max}$ of 1.439 MPa and has an $F_{r,\max}$ of 0.243 N.

\FloatBarrier

We apply the same monotonic increase constraint to the curve generator and run 40 iterations for each model (ET, MLP, and GOSM). CL-VSM using models with ET and MLP architectures generates higher designs with shapes similar to the initial best-performing design, successfully improving $F_{r,\max}$ by 11.52\% (from 0.243 N to 0.271 N) and 12.76\% (from 0.243 N to 0.274 N), respectively, as shown in Figure~\ref{fig:result_widerbase}(b) and (c). However, GOSM generates a design with a different curve shape, demonstrating an $F_{r,\max}$ improvement of 13.99\% (from 0.243 N to 0.277 N) compared to the design defined by the initial best-performing design from the filtered initial dataset, shown in Figure~\ref{fig:result_widerbase}(d). It not only presents the highest $F_{r,\max}$ but also the lowest $\sigma_{vM,max}$ of 1.412 MPa among all the designs presented in Figure~\ref{fig:result_widerbase}. These results show that the GOSM-based framework can potentially explore geometries beyond the initial best-performing sinusoidal parameterization and identify designs with improved $F_{r,\max}$ and $\sigma_{vM,max}$, as verified by FEA.

The results in Sections~\ref{sec:CL-VSM results} and~\ref{sec:CL-VSM non-interlockingresults} show that the GOSM-based framework achieves the best pull-off force within the three surrogate models. This performance may benefit from its geometric descriptors, which provide additional information about interface shape, and its feasibility classifier, which screens out candidates likely to cause FEA failures. Notably, GOSM produces a non-interlocking interface with a shorter contact length but a higher pull-off force than the MLP-optimized design. These findings suggest that geometry-aware inputs and feasibility screening contribute to GOSM's effectiveness, although their individual contributions have not been isolated.

\subsection{Analysis of non-interlocking design optimized results}\label{sec:analysys}

In general, the contact curve length determines the produced pull-off force, so empirically, the MLP-optimized design (Figure~\ref{fig:result_widerbase}(c)) with longer interface ($0.712\,\mathrm{mm}$) might be expected to produce a higher pull-off force compared to the GOSM-optimized design (Figure~\ref{fig:result_widerbase}(d)) with shorter interface ($0.668\,\mathrm{mm}$). The geometry of the GOSM-optimized design distributes stress more evenly among the cohesive elements, reducing stress concentrations in individual elements. This suggests that the closed-loop model can avoid stress concentrations and allow more cohesive elements to remain intact at larger separation distances, contributing to a higher pull-off force. 

\begin{figure}[ht]
    \centering
    \includegraphics[width=1\linewidth]{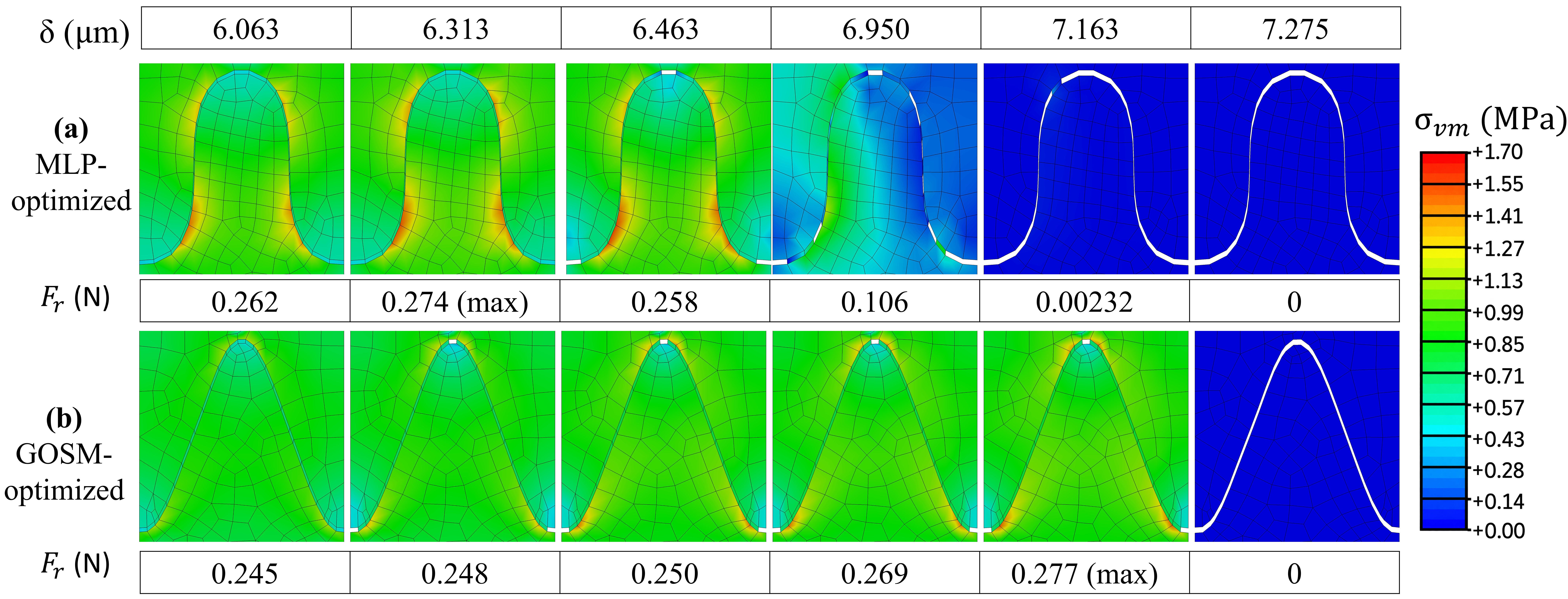}
        \caption{Illustrations of the disengagement process and damage to the cohesive layer for (a) the MLP-optimized best-performing design and (b) the GOSM-optimized best-performing design, and their $F_{r}$ magnitudes. The GOSM-optimized best-performing design has a geometry that distributes damage more evenly among the cohesive elements, avoiding concentration, and allows these elements to remain at larger separation distances.}
    \label{fig:non-interlocking_analysis}
\end{figure}

Figure~\ref{fig:non-interlocking_analysis} presents the disengagement process and damage to the cohesive layer of the MLP-optimized best-performing design (a) and the GOSM-optimized best-performing design (b). At $\delta = 6.463\,\mu{m}$, the cohesive elements located at the peak region and base region have failed and been deleted because the applied vertical displacement causes cohesive elements located at the peak region and base region to complete failure evolution first. At $\delta = 6.950\,\mu{m}$, some of the cohesive elements of the MLP-optimized best-performing design have failed and been deleted. Next, almost all the cohesive elements have been deleted at $\delta = 7.163\,\mu{m}$. However, at $\delta = 7.163\,\mu{m}$, the cohesive elements of the GOSM-optimized best-performing design still remain, except for those located at the peak region and base region. Compared to the MLP-optimized best-performing design, the GOSM-optimized best-performing design has more uniformly inclined sidewalls, which distribute damage more evenly among the cohesive elements, reducing localized damage and delaying the failure of individual elements. The cohesive elements of the GOSM-optimized best-performing design can remain over a longer separation distance ($\delta = 7.163\,\mu{m}$), with more cohesive elements retained, demonstrating the ability to withstand a higher pull-off force.

\FloatBarrier
\FloatBarrier

\subsection{OL-SOM results} \label{sec:OL-SOM results}

To examine the importance of closed-loop and iterative feedback in CL-VSM and to assess whether it can be replaced by a larger dataset, we consider an additional surrogate model in which the iterative feedback process is inactive. This means the new model has an open-loop and relies solely on the surrogate model to predict the pull-off force and effective stress. We refer to this model as the open-loop Surrogate Only Model (OL-SOM). Then we evaluate CL-VSM and OL-SOM by checking their performance in creating a geometry that withstands a higher pull-off force while keeping the maximum effective stress below the yield stress.

We train OL-SOM using three architectures, but we use a larger dataset to compensate for the lack of iterative feedback from FEA verification of the surrogate model's predictions. We generate additional training geometries by sampling $N$ and $P_1$ at finer intervals while keeping the same sampled values of $A$. The sampling interval for $N$ is reduced from 0.1 to 0.02. The sampling interval for $P_1$ is reduced from 0.1 to 0.05, while its range remains from 0 to 0.2. Combining the 43 values of $A$, 25 values of $N$, and five values of $P_1$ produces 5,375 geometries, forming what is hereafter called the large training dataset. Each geometry is evaluated using FEA, and the resulting geometry--response pairs are used to train OL-SOM.

\begin{figure}[ht]
    \centering
    \includegraphics[width=1\linewidth]{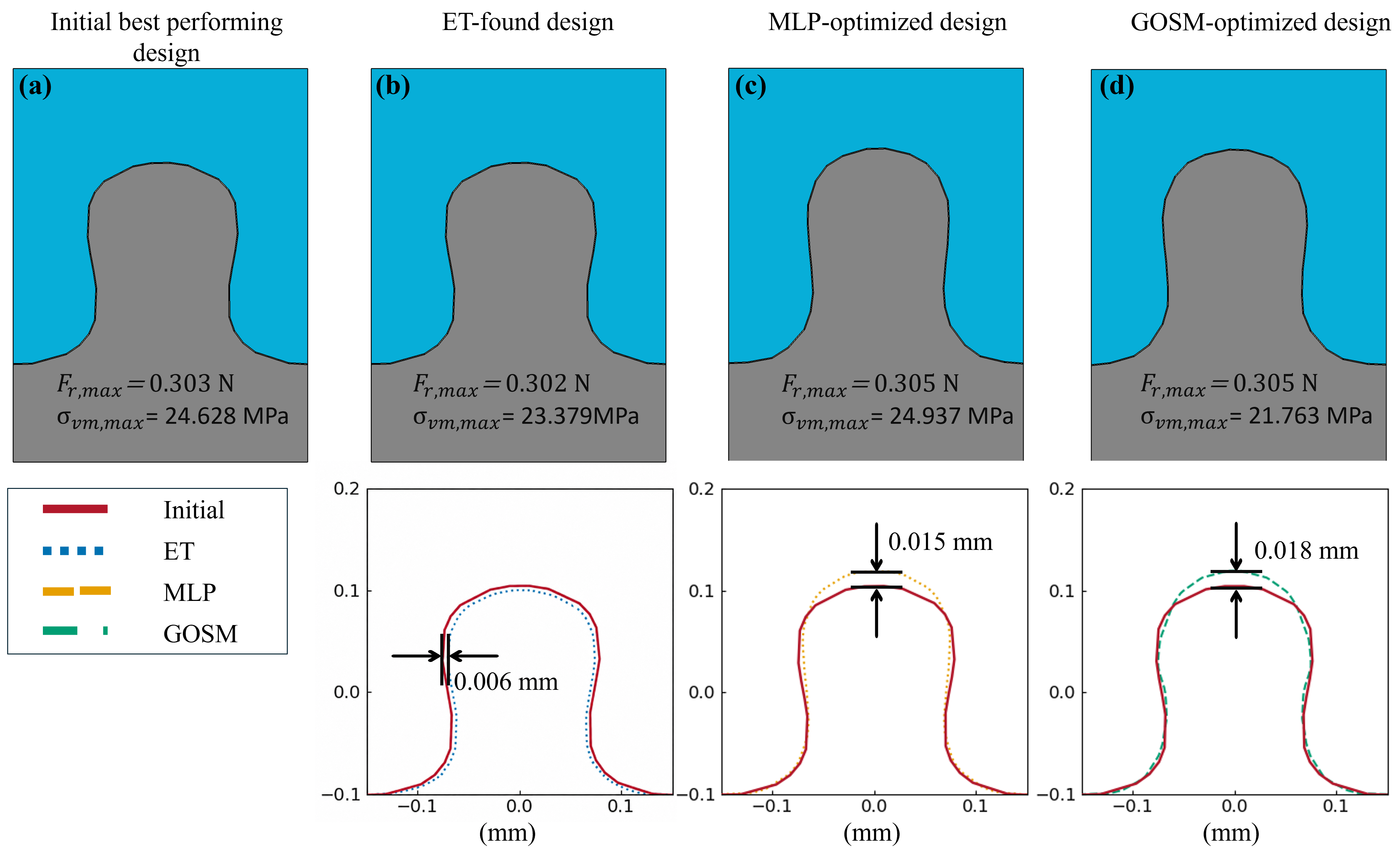}
        \caption{120 opportunities are fairly given to OL-SOM to search for an optimized result. (a) Initial best-performing design from the large training dataset with 5,375 samples. Above: best- performing designs obtained by ET (b), MLP (c), and GOSM (d). Below: Comparisons between the initial best-performing design from the large training dataset and the optimized design.}
    \label{fig:result_open}
\end{figure}

To fairly compare the geometric optimization ability of OL-SOM and CL-VSM and to reasonably evaluate the influence of the absence of iterative feedback, we use the same curve generator to generate 120 curve candidates under the guidance of OL-SOM and then input them into Abaqus to verify their actual mechanical responses. Figure~\ref{fig:result_open} (a) presents the initial best-performing design from the large training dataset, which has an $F_{r,max}$ of 0.303 N, with parameters $A=0.33$, $N=1.38$, and $P_1=0.05$. 
\FloatBarrier

Figures~\ref{fig:result_open}(b), (c), and (d) present the designs found by ET, MLP, and GOSM and the comparisons between the initial best-performing design from the large training dataset and the corresponding designs. ET-based OL-SOM failed to find better results within 120 search opportunities, whereas MLP- and GOSM-based OL-SOM did. Under the condition that $\sigma_{vM,max}$ does not exceed the yield stress (25 MPa), both MLP-based and GOSM-based OL-SOM achieve a maximum $F_{r,max}$ of 0.305 N, which is lower than the maximum $F_{r,max}$ obtained by CL-VSM using each of the three architectures. Thus, the MLP-based and GOSM-based OL-SOM frameworks improve the pull-off force by 0.66\% compared with the initial best-performing design from the large training dataset.

\subsection{Comparison between closed-loop and open-loop}
\begin{figure}[ht]
    \centering
    \includegraphics[width=0.6\linewidth]{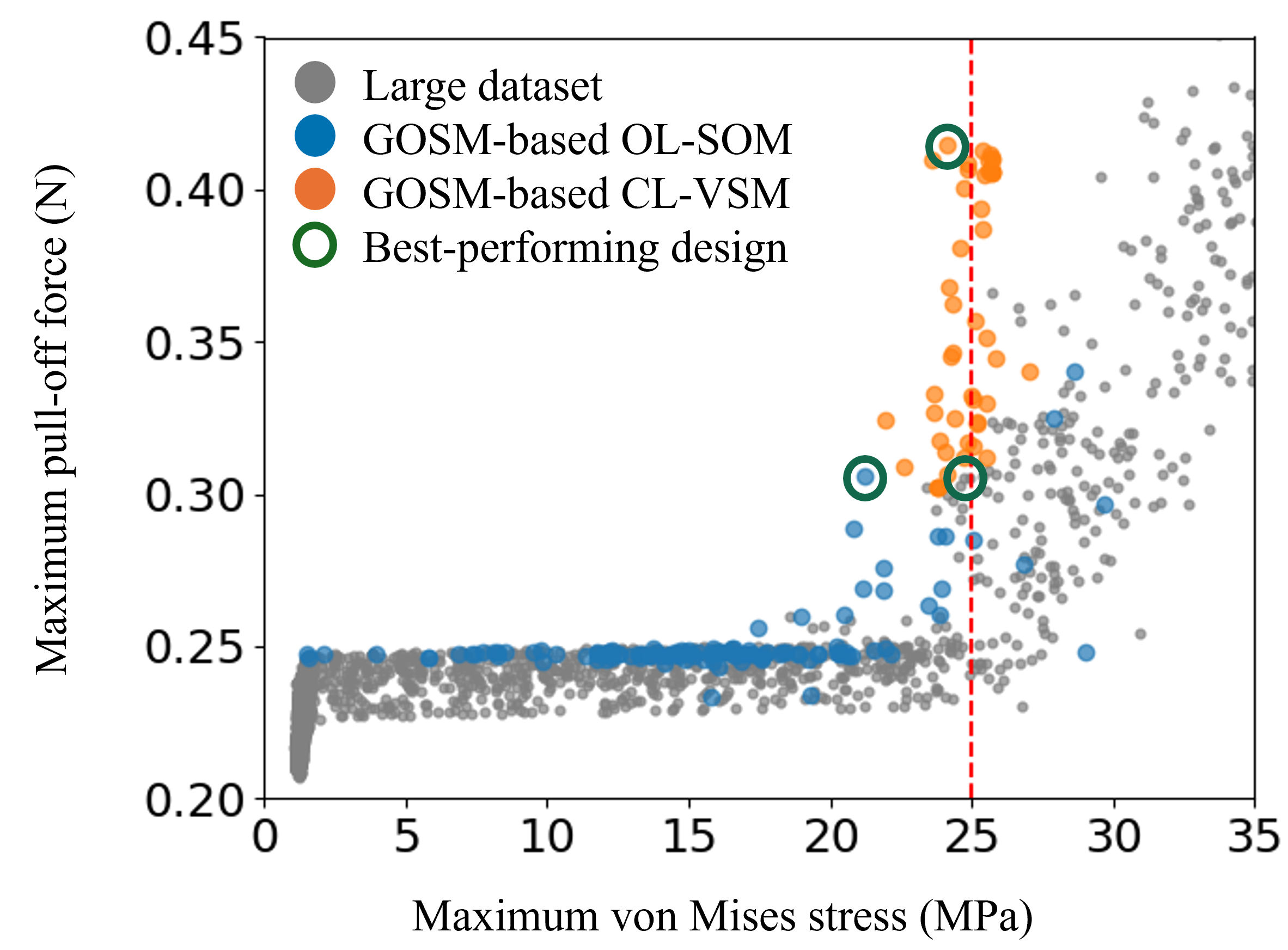}
        \caption{Distribution of designs and their mechanical responses: gray represents the large training dataset; blue represents candidates found by GOSM-OL-SOM with 120 opportunities; and orange represents candidates found by GOSM-CL-VSM over 40 iterations (3 candidates per iteration). The red dashed line separates candidates whose $\sigma_{vM,max}$ is below the yield stress from those whose $\sigma_{vM,max}$ is above it. Green circles highlight the designs with the highest $F_{r,\max}$ within their respective categories while remaining below the yield stress. The figure underscores the ability of the closed-loop approach in exploring designs that deviate from the original dataset. Samples with $\sigma_{vM,max} > 35\,\mathrm{MPa}$ are not shown for better plot readability.}
    \label{fig:120_iteration}
\end{figure}

The GOSM-based framework yields the best results, so only it is discussed here. Figure~\ref{fig:120_iteration} presents the mechanical responses of the large training dataset (gray), GOSM-based OL-SOM (blue), and GOSM-based CL-VSM (orange). Below the yield stress, many samples from the large dataset are distributed around an $F_{r,max}$ of 0.25 N because most of them are non-interlocking designs. Above the yield stress, the samples show that higher $F_{r,max}$ generally corresponds to higher $\sigma_{vM,max}$ as interlocking designs dominate. Samples found by OL-SOM follow a similar trend because it is trained on a large dataset. However, the results obtained by CL-VSM cluster near the yield-stress line. This is reasonable because our goal is to find samples with higher $F_{r,max}$ while keeping $\sigma_{vM,max}$ below the yield stress. Thus, regarding this goal, CL-VSM achieves higher pull-off forces while remaining below the yield stress.

In addition to better performance in increasing the pull-off force, the CL-VSM framework only takes 505 minutes (358 minutes for generating 645 cases and 147 minutes for running the framework), using one CPU for Abaqus and 20 CPUs for surrogate model training, and requires 765 FEA simulations (645 cases for initial training and 120 cases for framework iteration), whereas OL-SOM takes 3,016 minutes for the 5,375 FEA simulations alone. Therefore, CL-VSM achieves a much greater improvement in pull-off force than OL-SOM while requiring fewer FEA simulations. These results suggest that updating the surrogate model through iterative feedback can be more computationally efficient than relying on a larger fixed training dataset when generating training data is time-consuming.

\FloatBarrier

\section{Conclusions}
This study presents a computational framework for the systematic design of self-complementary interfaces with enhanced mechanical retention under prescribed structural constraints. By integrating machine-learning-guided geometry optimization with iterative FEA verification, the framework identifies effective surface architectures for interfaces governed by geometric interlocking and interfacial adhesion. The optimized interfaces show that mechanical retention depends on both interface geometry and the progression of deformation and damage. For non-interlocking interfaces, the GOSM-optimized design achieves a higher pull-off force than the MLP-optimized design despite having a shorter contact length. We investigated different surrogate architectures, including ET, MLP, and GOSM, for both interlocking and non-interlocking interfaces. Among these approaches, GOSM achieved the greatest improvements in pull-off force capability, demonstrating the benefits of incorporating geometric descriptors and multitask predictions of pull-off force, effective stress, and design feasibility into surrogate-guided optimization. The cohesive-damage analysis associates this improvement with the retention of more active cohesive elements at larger separation distances. This finding highlights the importance of interface shape and damage progression beyond contact length alone.

A central finding of this work is that the effectiveness of surrogate-assisted optimization depends not only on the amount of training data but also on how new data are selected and incorporated into the learning process. For interlocking interfaces, by iteratively evaluating promising candidate geometries using FEA and incorporating their verified mechanical responses into the training dataset, the closed-loop framework achieved a 37.09\% improvement in pull-off force using 765 FEA evaluations. In comparison, an open-loop approach employing a substantially larger, fixed dataset of 5,375 FEA evaluations achieved only a 0.66\% improvement. Although these improvements were measured relative to slightly different initial designs, the results demonstrate that targeted, iterative FEA feedback can achieve substantially better optimization outcomes with fewer high-fidelity simulations for the investigated problem.

By combining geometry-aware surrogate modeling with iterative high-fidelity feedback, the proposed framework provides an effective and data-efficient approach for designing self-complementary interfaces with enhanced mechanical retention while satisfying structural integrity constraints. Although demonstrated for self-complementary interfaces involving geometric interlocking and interfacial adhesion, this approach offers a foundation for extending closed-loop surrogate-assisted optimization to other mechanical systems involving complex geometries, computationally expensive simulations, and competing mechanical performance requirements.

\section{Declaration of competing interests}
The authors declare that they have no competing interests.

\section{Data and code availability}
The framework code is available at

\url{https://github.com/YufengXi0221/ML-for-geometry-optimization}.

The initial training dataset and the results for the interlocking and non-interlocking designs are available on Zenodo at 

\url{https://doi.org/10.5281/zenodo.23889683}.

\section{Ethics statement}
This study did not involve human participants or animal experiments
and did not require ethical approval.

\section{Funding statement}
This work was funded by the University of Rochester's Center
for Integrated Research Computing.
\bibliographystyle{unsrt}
\bibliography{re}

\clearpage
\setcounter{section}{0}
\setcounter{figure}{0}
\setcounter{table}{0}

\renewcommand{\thefigure}{S\arabic{figure}}
\renewcommand{\thetable}{S\arabic{table}}
\renewcommand{\thesection}{S\arabic{section}}





\begin{center}
    \huge \textbf{Supplementary Materials} \normalsize
\end{center}

\section{Descriptors of GOSM Input}
To help the model better understand geometry, instead of using all the coordinates of the curve, we used only seven pairs of coordinates as control points and eighteen scalar descriptors to comprehensively describe the curve's features. Seven control points are chosen empirically to balance capturing important curve features with keeping the input manageable. This choice is not unique; other numbers, such as six or eight, could also be used. We combined the seven pairs of control-point coordinates and eighteen descriptors into 32 features, then input them into the model. Compared with using all 100 pairs of coordinates, using 32 features may result in the loss of curve details and depends heavily on well-chosen descriptors. First, the sinusoidal function is not complex, so retaining only the control points generally preserves sufficient information. Moreover, our framework can accommodate additional control points to handle more complicated geometries. Second, we selected the descriptors based on geometric features, which are listed in Table 1.

\begingroup
\small
\setlength{\tabcolsep}{4pt}
\renewcommand{\arraystretch}{1.15}

\begin{longtable}{
    p{0.28\textwidth}
    p{0.37\textwidth}
    p{0.35\textwidth}
}
\caption{Input geometry descriptors to the GOSM surrogate model.}
\label{tab:gosm_descriptors}\\

\toprule
\textbf{Descriptor} &
\textbf{Definition} &
\textbf{Physical interpretation} \\
\midrule
\endfirsthead

\multicolumn{3}{c}{
    \tablename\ \thetable{} -- Continued from the previous page
}\\
\toprule
\textbf{Descriptor} &
\textbf{Definition} &
\textbf{Physical interpretation} \\
\midrule
\endhead

\midrule
\multicolumn{3}{r}{Continued on the next page}\\
\endfoot

\bottomrule
\endlastfoot

\texttt{x\_start}
&
$x_0$
&
First \(x\)-coordinate of the ordered curve. \\
\midrule

\texttt{x\_end}
&
$x_{n}$
&
Last \(x\)-coordinate of the ordered curve. \\
\midrule

\texttt{x\_range}
&
$\displaystyle
\max_i(x_i)-\min_i(x_i)$
&
Total range occupied by the curve in the \(x\)-direction. \\
\midrule

\texttt{net\_x\_span}
&
$\displaystyle
x_{n}-x_0$
&
Signed difference between the final and initial \(x\)-coordinates. \\
\midrule

\texttt{arc\_length}
&
$\displaystyle
\sum_{i=0}^{n-2}
\sqrt{
    (x_{i+1}-x_i)^2+
    (y_{i+1}-y_i)^2
}$
&
Total length of the ordered curve. \\
\midrule

\texttt{max\_abs\_curvature}
&
$\displaystyle
\max_i \left|\kappa_i\right|$
&
Largest absolute curvature along the curve, indicating the sharpest local bend. \\
\midrule

\texttt{rms\_curvature}
&
$\displaystyle
\sqrt{
    \frac{1}{n}
    \sum_{i=0}^{n-1}\kappa_i^2
}$
&
Root-mean-square curvature, representing the overall bending intensity. \\
\midrule

\texttt{outer\_wall\_clearance}
&
$\displaystyle
y_0-
\max_{1\leq i\leq n-2}(y_i)$
&
Clearance between the outer endpoint and the largest interior horizontal offset. \\
\midrule

\texttt{symmetry\_wall\_clearance}
&
$\displaystyle
\min_{1\leq i\leq n-2}(y_i)
-y_{n-1}$
&
Clearance between the smallest interior offset and the symmetry endpoint. \\
\midrule

\texttt{start\_tangent\_x}
&
$\displaystyle
\frac{x'(0)}
{\sqrt{x'(0)^2+y'(0)^2}}$
&
Normalized \(x\)-component of the tangent vector at the first endpoint. \\
\midrule

\texttt{start\_tangent\_y}
&
$\displaystyle
\frac{y'(0)}
{\sqrt{x'(0)^2+y'(0)^2}}$
&
Normalized \(y\)-component of the tangent vector at the first endpoint. \\
\midrule

\texttt{end\_tangent\_x}
&
$\displaystyle
\frac{x'(1)}
{\sqrt{x'(1)^2+y'(1)^2}}$
&
Normalized \(x\)-component of the tangent vector at the final endpoint. \\
\midrule

\texttt{end\_tangent\_y}
&
$\displaystyle
\frac{y'(1)}
{\sqrt{x'(1)^2+y'(1)^2}}$
&
Normalized \(y\)-component of the tangent vector at the final endpoint. \\
\midrule

\texttt{y\_range}
&
$\displaystyle
\max_i(y_i)-\min_i(y_i)$
&
Total range occupied by the curve in the \(y\)-direction. \\
\midrule

\texttt{peak\_s}
&
$\displaystyle
s_{\operatorname*{arg\,max}_i(y_i)}$
&
Normalized arc-length position at which the maximum \(y\)-coordinate occurs. \\
\midrule

\texttt{mean\_abs\_dx\_ds}
&
$\displaystyle
\frac{1}{n}
\sum_{i=0}^{n-1}
\left|
    \frac{dx}{ds}\bigg|_i
\right|$
&
Mean absolute rate of change of \(x\) along the normalized curve path. \\
\midrule

\texttt{mean\_abs\_dy\_ds}
&
$\displaystyle
\frac{1}{n}
\sum_{i=0}^{n-1}
\left|
    \frac{dy}{ds}\bigg|_i
\right|$
&
Mean absolute rate of change of \(y\) along the normalized curve path. \\
\midrule

\texttt{backtrack\_length}
&
$\displaystyle
\sum_{i=0}^{n-2}
\max(x_i-x_{i+1},0)$
&
Accumulated distance over portions of the ordered curve where \(x\) decreases. \\

\end{longtable}
\endgroup
\FloatBarrier

Nevertheless, the advantages of using 32 features are more significant. First, although both GOSM and MLP use neural-network-based architectures and GOSM has an additional feasibility-aware head, GOSM still required 8.58\% less training time than MLP (GOSM: 8813.46 seconds; MLP: 9641.15 seconds). Smaller, more effective inputs are a more reasonable choice, especially for our framework, which relies on a small training dataset. Second, comprehensive descriptors provide geometry-aware information that cannot be directly provided by coordinate-only inputs. Third, using these features can filter out redundant information and noise from coordinates, reducing the likelihood of model overfitting. The geometry-optimized GOSM exhibits a higher $F_{r,max}$ than the MLP-optimized one, supporting these advantages.

\section{Surrogate Model Performance verification of MLP and ET Architecture}
\begin{figure}[ht]
    \centering
    \includegraphics[width=\linewidth]{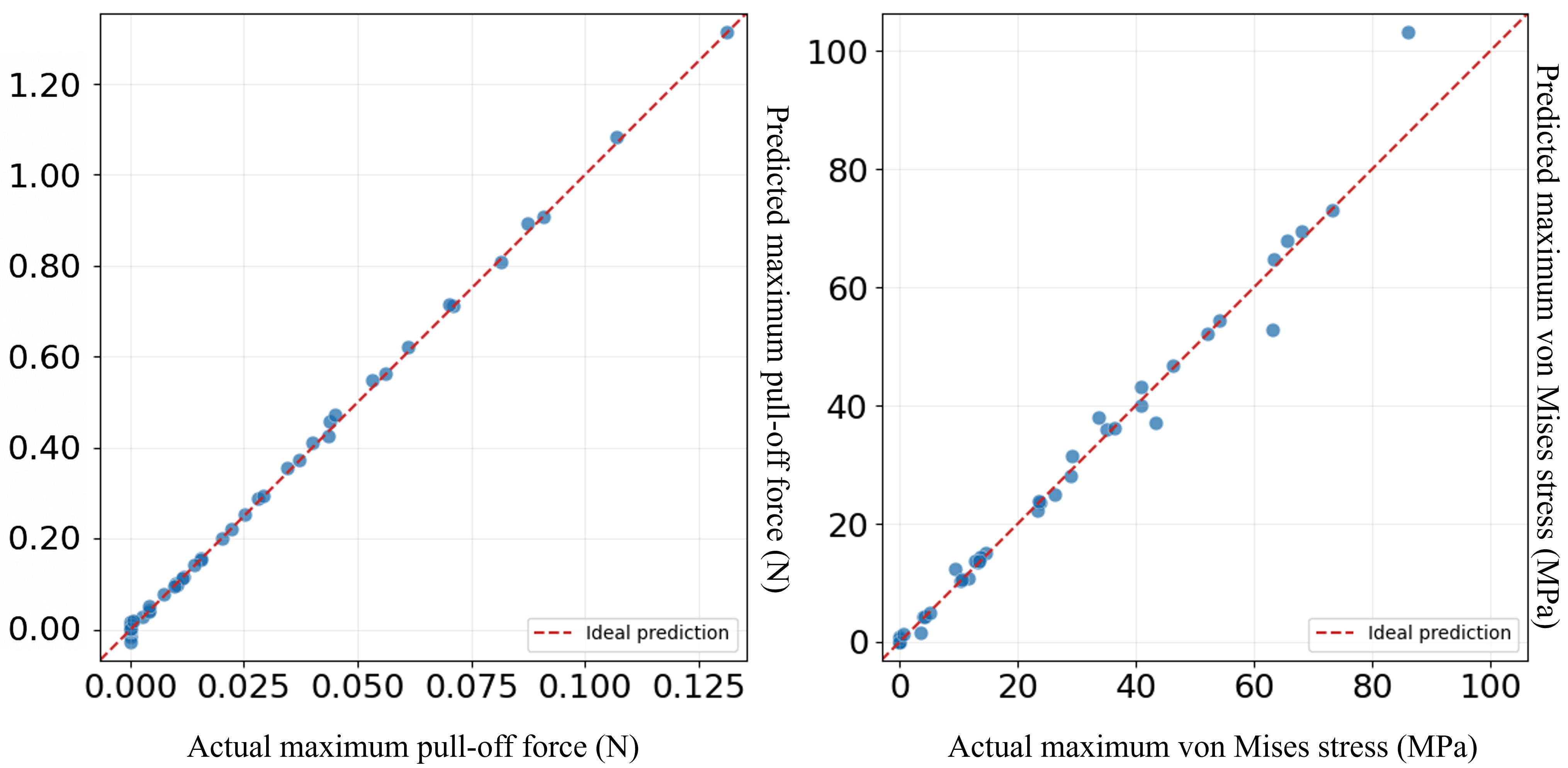}
    \caption{Predicted and FEA-verified magnitudes on the test set for the MLP with a 256--128--64-neuron architecture: (a) maximum pull-off force and (b) maximum von Mises stress.}
    \label{fig:mlp_verification}
\end{figure}

\begin{figure}[ht]
    \centering
    \includegraphics[width=\linewidth]{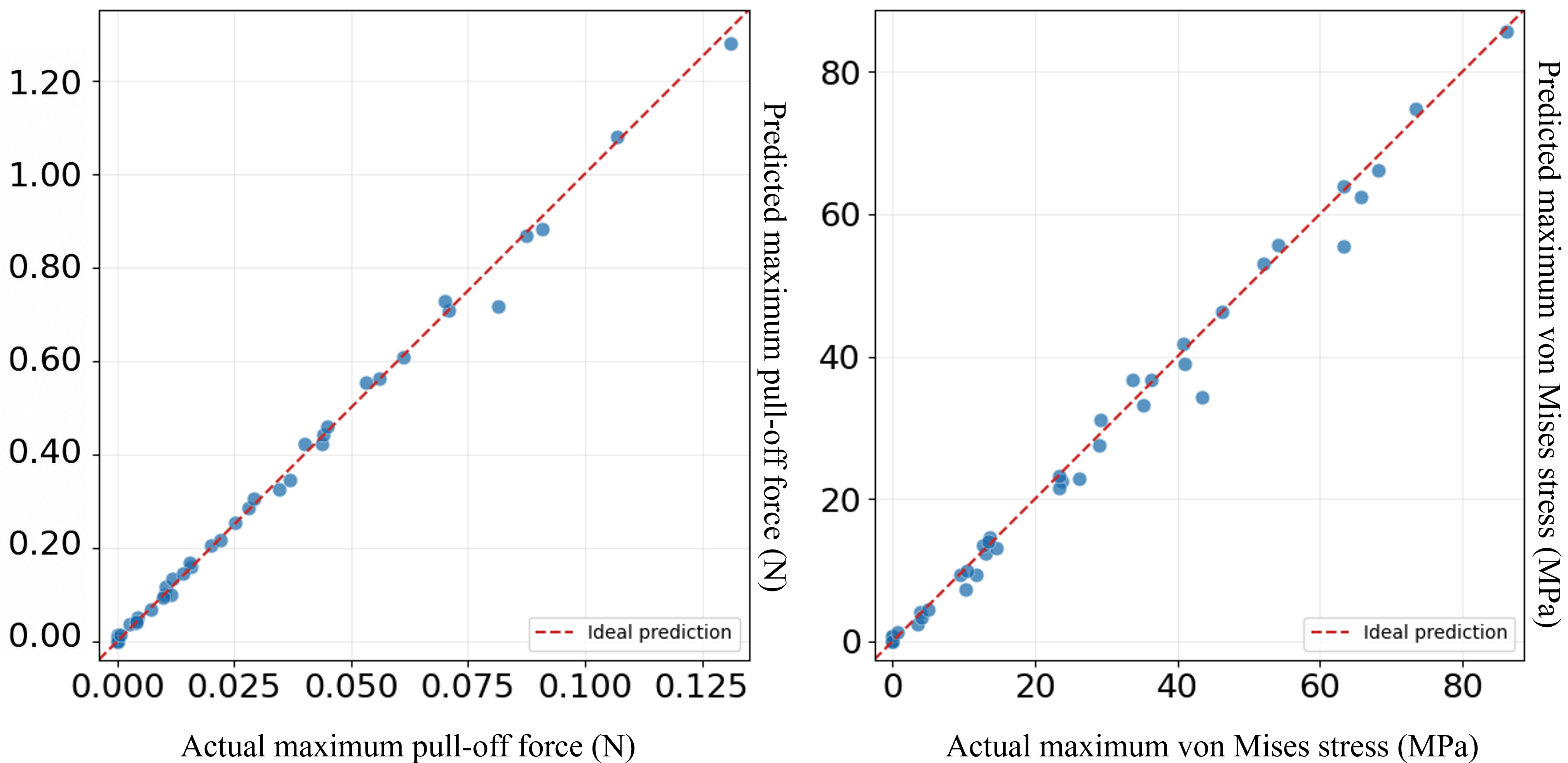}
    \caption{Predicted and FEA-verified values on the test set for the ET with 300 decision trees architecture: (a) maximum pull-off force and (b) maximum von Mises stress.}
    \label{fig:ET_verification}
\end{figure}

We divide the initial training data set of 645 cases into training and testing sets in a ratio of \(8:2\), and Figure~\ref{fig:mlp_verification} and ~\ref{fig:ET_verification} present the accuracies of each model, respectively.

\FloatBarrier

\FloatBarrier

Thus, we believe that for MLP and ET, the settings of 256-128-64 neurons and 300 decision trees achieve acceptable performance.

\end{document}